\documentclass[a4paper, 11pt]{article}

\usepackage[utf8]{inputenc}
\usepackage[T1]{fontenc}
\usepackage[hidelinks]{hyperref}
\usepackage{url}
\usepackage{booktabs}
\usepackage{amsfonts}
\usepackage{nicefrac}
\usepackage{microtype}
\usepackage{xcolor}
\usepackage{amsmath}
\usepackage[numbers,sort&compress]{natbib}
\usepackage{fullpage}
\usepackage{subcaption}

\usepackage[]{color-edits}% suppress

\addauthor{YS}{blue}

\addauthor{MF}{red}

\addauthor{AF}{green}

\addauthor{TP}{purple}

\usepackage{amsmath, amssymb, amsthm}
\usepackage{enumitem}
\usepackage{tikz} 
\usepackage[ruled,vlined,linesnumbered]{algorithm2e}
\usepackage{algpseudocode}
\usepackage{listings}
\usepackage{tikz}
\usepackage{amsmath}
\usepackage{xcolor}
\usepackage{mathtools}
\usepackage{algpseudocode}
\usepackage{thmtools, thm-restate}
\usepackage{subcaption}

\usetikzlibrary{positioning}
\usetikzlibrary{fit}
\usetikzlibrary{arrows.meta}

\algrenewcommand\algorithmicrequire{\textbf{Input:}}
\algrenewcommand\algorithmicensure{\textbf{Output:}}

\allowdisplaybreaks

\usepackage{pgfplots}
\pgfplotsset{compat=1.18}

\newtheorem{theorem}{Theorem}[section]

\newtheorem{innercommon}{X}[section]

\newtheorem{definition}[innercommon]{Definition}
\newtheorem{lemma}[innercommon]{Lemma}

\newtheorem{remark}[innercommon]{Remark}
\newtheorem{proposition}[innercommon]{Proposition}
\newtheorem{maintheorem}{Main Theorem}

\newcommand\blfootnote[1]{%
  \begingroup
  \renewcommand\thefootnote{}%
  \NoHyper\footnote{#1}\endNoHyper
  \addtocounter{footnote}{-1}%
  \endgroup
}

\title{Pairwise Maximin Share and Its Epistemic Relaxation:\\ Improved Approximations and Impossibilities}

\author{
Michal Feldman$^\ast$
\quad
Yael Nissan$^\dagger$
}

\date{October 2026}

\begin{document}

\maketitle

\blfootnote{
This project has been partially funded by the European Research Council (ERC) under the European Union's Horizon Europe Program (FACT, grant agreement No.~101170373), by an Amazon Research Award, and by the Israel Science Foundation Breakthrough Program (grant No.~2600/24).}
\blfootnote{$^\ast$Tel Aviv University, Israel. Email: \texttt{mfeldman@tauex.tau.ac.il}}
\blfootnote{$^\dagger$Tel Aviv University, Israel. Email: \texttt{yaelshemesh@mail.tau.ac.il}}

\begin{abstract}
    We study the pairwise maximin share (PMMS) fairness notion for the allocation of indivisible goods among agents with additive valuations, together with its epistemic relaxation, epistemic PMMS (EPMMS). Prior work showed that \(4/5\)-PMMS allocations exist when agents share an identical ranking of the goods, and, via a reduction to identical rankings, that \(4/5\)-EPMMS allocations exist for general additive valuations. We improve both guarantees and add new impossibility results.

For general additive valuations, we show that EPMMS allocations exist up to a factor of \(2(\sqrt{2}-1)\approx 0.8284\). Our proof uses an approximate lone-divider approach and a no-regret lemma for which this factor is tight. Under identical rankings, we give a polynomial-time variant of multiplicative envy-cycle elimination that simultaneously approximates PMMS and envy-freeness up to any good (EFX), with factors of approximately \(0.8091\) and \(0.9436\), respectively. The reduction to identical rankings yields the same simultaneous approximation
factors for EPMMS and epistemic EFX in polynomial time for general additive valuations.

We also show that PMMS allocations need not exist even for three agents with the same strict ranking of the goods. Moreover, we use an instance with two valuation types to improve the upper bound on the PMMS approximation factor for general additive valuations from \(78/79 \approx 0.98734\) to \((\sqrt{79}-5)/4\approx 0.97205\).
\end{abstract}
\newpage
\clearpage

\section{Introduction}

We study the fair allocation of a set of indivisible goods among $n$ agents with additive valuations. For two agents, the canonical solution is the \emph{cut-and-choose} mechanism: one agent divides the goods into two bundles and the other picks their preferred bundle. A central challenge in fair division is to identify properties of cut-and-choose that extend beyond two agents.

\citet*{CaragiannisKMPSW2019} proposed two such properties. The first is \emph{envy-freeness up to any good} (EFX), which requires that any envy of agent $i$ towards agent $j$ disappears after hypothetically removing any single good from $j$'s bundle. The second is \emph{pairwise maximin share} (PMMS): for every pair of agents $i$ and $j$, imagine running cut-and-choose over their combined goods $X_i \cup X_j$; PMMS requires that agent $i$ receives at least the value she could secure as the cutter, namely $\mu_i(2, X_i \cup X_j) = \max_{(A,B)} \min\{v_i(A), v_i(B)\}$, where the maximum ranges over all partitions $(A,B)$ of $X_i \cup X_j$. When every agent assigns positive value
to every good, PMMS is strictly stronger than EFX \cite{CaragiannisKMPSW2019,ByrkaMP25,GargS2025}.

Whether EFX allocations always exist for additive valuations is a long-standing open problem. For PMMS, \citet{Aziz26PMMS} gave a counterexample with four additive agents of two types. \citet*{Golz26} and \citet*{BeiLLLT26} showed that PMMS allocations can fail to exist already for three additive agents. This shifts the focus to two questions: (i) what is the best approximation of PMMS that can be guaranteed, and (ii) which natural relaxations of PMMS can be guaranteed exactly. The best known approximation of PMMS for general additive valuations is $(\sqrt{17}-1)/4 \approx 0.781$, due to \citet*{Kurokawa17}, while the previous best upper bound was $78/79~ \approx 0.987$ \cite{Golz26}.

Recent work by \citet*{FeldmanFNP26} initiated the study of \emph{epistemic PMMS} (EPMMS), an epistemic relaxation of PMMS, analogous to the epistemic relaxation of EFX introduced by \citet*{CaragiannisGRSV25}. An allocation is EPMMS if every agent $i$ could hypothetically rearrange the goods held by the other agents into bundles such that, from $i$'s perspective, she is PMMS-satisfied with respect to each of them. \citet*{FeldmanFNP26} showed that EPMMS allocations exist for bivalued valuations, for three additive agents, and for two types of additive agents. They further showed that $4/5$-EPMMS allocations exist and can be computed efficiently for general additive valuations. The latter result follows from a reduction showing that any approximation guarantee for PMMS under \emph{identical rankings}, where all agents rank the goods in the same order, extends to EPMMS under general additive valuations. Combined with a proof that the Envy Cycle Elimination algorithm \cite{LiptonMMS04} yields $4/5$-PMMS allocations under identical rankings, this establishes the $4/5$-EPMMS guarantee.

In this paper, we improve both of these approximation guarantees and complement them with two impossibility results.

\subsection{Our Results}

\paragraph{Improved EPMMS approximation.}
Our first result improves the existential guarantee for arbitrary additive valuations, establishing a $
2(\sqrt2-1)\approx0.8284271
$-approximation to EPMMS.
\begin{maintheorem}[Additive Valuations]
    Every instance with additive valuations admits a $2(\sqrt2-1)$-EPMMS allocation.
\end{maintheorem}

The proof uses a no-regret lemma for bundles rejected by an agent. The removal of any collection of rejected bundles leaves a leximin partition whose parts are all $2(\sqrt2-1)$-EPMMS-feasible in the original instance. The lone-divider framework then allocates these bundles. Unlike the previous $4/5$ result, this proof does not establish polynomial-time computation. We further show that the analysis is tight, namely, $2(\sqrt2-1)$ is the largest factor for which the no-regret lemma holds (Theorem~\ref{thm:completion_tight}).

% The guarantee holds for any number of agents, goods, and valuation types. The proof does not go through the reduction to identical rankings. Instead, it works directly with each agent's family of \emph{feasible} bundles, namely those bundles that admit an EPMMS certificate. The key step is a \emph{No-Regret lemma}: if an agent rejects all singletons, then after removing any $q < n$ disjoint bundles that she rejects, the remaining goods can be partitioned into $n-q$ bundles that she accepts. Combined with an alternating-path matching argument, this yields the theorem. We further show that \mfe{the analysis is tight}, namely, $2(\sqrt2-1)$ is the largest factor for which the completion lemma holds (Proposition~\ref{prop:completion_tight}).

\paragraph{Beyond $4/5$-PMMS under identical rankings.}
\citet*{FeldmanFNP26} showed that the $4/5$ approximation guarantee of Envy Cycle Elimination under identical rankings is tight. Our second result shows that a modification of the algorithm surpasses this barrier.

\begin{maintheorem}[PMMS under Identical Rankings]
Every instance with additive valuations and identical rankings
admits an allocation that is simultaneously $\alpha^*$-PMMS
and $\beta'$-EFX, where
\[
    \alpha^* = \frac{16-2\sqrt{19}}{9} \approx 0.8091,
    \qquad
    \beta' = \frac{2\sqrt{19}-4}{5} \approx 0.9436.
\]

More generally, for every $\beta\in[\beta',1]$, such an instance
admits an allocation that is simultaneously $\beta$-EFX
and $\alpha(\beta)$-PMMS, where $\alpha(\beta)=\frac{4}{4+\beta}$.

In both cases, such an allocation can be computed in polynomial time.
\end{maintheorem}

The algorithm differs from Envy Cycle Elimination in two ways. First, it starts from a carefully chosen partial EFX allocation consisting of singletons of top goods and \emph{symmetric pairs}, which guarantees that every agent initially values her bundle at least twice as much as every unallocated good. Second, envy cycles are rotated only when every participating agent gains a multiplicative factor greater than $1/\beta$ in utility. This requirement of a multiplicative improvement is key to surpassing the tight $4/5$ bound. 
% \mfe{As an immediate corollary of Theorem~\ref{thm:ordered_pmms} and the reduction of \cite{FeldmanFNP26}, every instance with general additive valuations admits an $\approx 0.809$-EPMMS allocation computable in polynomial time, improving upon the previous guarantee of \cite{FeldmanFNP26}.}

Combining Theorem~\ref{thm:ordered_pmms} with the reduction of \cite{FeldmanFNP26} from EPMMS under general additive valuations to PMMS under identical rankings yields the following corollary.

\begin{restatable}{corollary}{corpolyepmms}
\label{cor:poly_epmms}
Every instance with additive valuations admits an $\alpha$-EPMMS allocation, where $\alpha = \frac{16-2\sqrt{19}}{9} \approx 0.8091$. Moreover, such an allocation can be computed in polynomial time.
\end{restatable}

\paragraph{Impossibility results for PMMS.}
We consider two restrictions under which EFX allocations are known to exist, namely identical rankings~\cite{PlautR17} and two types of additive valuations~\cite{Mahara2025}. Our first result shows that even a common strict ranking of all goods does not guarantee the existence of a PMMS allocation.

\begin{maintheorem}(Identical Rankings Counterexample)
    There exists an instance with three additive agents and $15$ goods, in which all agents have the same strict ranking of the goods, but no PMMS allocation exists.
\end{maintheorem}

The result is obtained by applying a general reduction to the nine-good counterexample of \citet*{Golz26}. The reduction transforms any three-agent instance with positive integer additive valuations into one with a common strict ranking of the goods while preserving the non-existence of PMMS allocations. 

For two valuation types, \citet{Aziz26PMMS} gave an instance with four agents and $52$ goods that admits no PMMS allocation. Our second construction gives a quantitative bound on the approximation to PMMS that can be guaranteed in this setting.

\begin{maintheorem}
    There exists an instance with six agents of two types and $25$ goods whose optimal PMMS approximation factor is $t=(\sqrt{79}-5)/4\approx 0.97205$.
\end{maintheorem}

Thus, although EPMMS allocations always exist for two valuation types~\cite{FeldmanFNP26}, no PMMS factor greater than $t$ can be guaranteed even in this setting. This also improves the previous upper bounds of $226/227\approx 0.9956$~\cite{BeiLLLT26} and $78/79\approx 0.9873$~\cite{Golz26} for general additive valuations.

\subsection{Related Work}
\label{sec:related}

\paragraph{Approximating PMMS and EFX.}
Amanatidis, Birmpas, and Markakis~\cite{AmanatidisBM2018} showed that every
EFX allocation is $2/3$-PMMS and that this factor is tight even for two
agents with identical valuations. In the other direction, for every
$0<\alpha<1$, an $\alpha$-PMMS allocation can have an arbitrarily small
EFX factor \cite[Proposition~4.8]{AmanatidisBM2018}. This motivates seeking allocations that approximate both
notions simultaneously. For general additive valuations, Kurokawa~\cite{Kurokawa17}
gave a polynomial-time $(\sqrt{17}-1)/4$-approximation to PMMS.
Building on his approach, Amanatidis, Markakis, and Ntokos~\cite{AmanatidisNM20}
obtained simultaneous PMMS and EFX factors of approximately $0.717$ and
$0.618$, respectively. Their algorithm requires a multiplicative improvement
for certain agents to give up their initial pair of goods. Our algorithm
uses a multiplicative threshold for every agent throughout envy-cycle
elimination and exploits the common ranking of the goods.

Under identical rankings, Plaut and Roughgarden~\cite{PlautR17} showed that
allocating the goods in their common order using envy-cycle elimination
yields an EFX allocation. Feldman et al.~\cite{FeldmanFNP26}
showed that the same algorithm yields $4/5$-PMMS via a reduction to non-degenerate
instances. They also showed that the bound is tight for this approach.

\paragraph{Epistemic fairness.}
Aziz et al.~\cite{AzizBCGL18} studied epistemic envy-freeness in a model
where a social graph specifies which bundles each agent observes. When an
agent observes only her own bundle, she asks whether the other goods can be
allocated in a way that eliminates her envy. Caragiannis et al.~\cite{CaragiannisGRSV25}
applied this idea to EFX and gave a polynomial-time algorithm for EEFX under
additive valuations. Their algorithm uses an EFX allocation of an ordered
instance to determine a picking sequence for the original instance.
Feldman et al.~\cite{FeldmanFNP26} used a related reduction to obtain
$4/5$-EPMMS for additive valuations. A different approach, due to Akrami and
Rathi~\cite{AkramiN24}, establishes EEFX for general monotone valuations
using the lone-divider method. If an agent rejects a bundle, every bundle
that is EEFX-feasible for her after its removal was already feasible in the
original instance. Feldman et al.~\cite{FeldmanFNP26} showed that the
analogous property for EPMMS can fail even with three agents and six goods.
We prove an approximate version for bundles in a leximin partition of the
remaining goods.

\paragraph{Non-existence of PMMS.}
When all agents have the same valuation, Barman et al.~\cite{BarmanBKN2017}
showed that a leximin allocation satisfies the stronger groupwise maximin
share guarantee, which requires MMS within every coalition. Already with
two distinct additive valuations, exact PMMS can fail. Aziz~\cite{Aziz26PMMS}
gave a counterexample with four agents and $52$ goods in which two agents
have each valuation. G\"olz~\cite{Golz26} gave a counterexample with three
agents and nine goods, and a separate instance with optimal PMMS factor
$78/79$. Bei et al.~\cite{BeiLLLT26} proved non-existence through a
reduction from chores to goods and gave an instance with optimal factor
$226/227$. Our three-agent construction shows that non-existence persists
even when the agents share a strict ranking of all goods. Our two-type
construction improves the upper bound on the PMMS approximation factor
to $(\sqrt{79}-5)/4$.

\section{Model and Preliminaries}
\label{sec:model}

We consider a set of $n$ agents, $N = \{1,2,\ldots,n\}$, and a set $M$ of $m$ indivisible goods. Each agent $i \in N$ has a nonnegative additive valuation $v_i : 2^M \to \mathbb{R}_{\geq 0}$, that is, $v_i(S) = \sum_{g \in S} v_i(g)$ for every $S \subseteq M$, where we write $v_i(g)$ instead of $v_i(\{g\})$.

An allocation is a partition $X = (X_1, \ldots, X_n)$ of $M$ into $n$ pairwise disjoint (possibly empty) bundles, where $X_i$ is the bundle of agent $i$. We denote by $\Pi_k(S)$ the set of all partitions of a set $S$ into $k$ (possibly empty) parts; parts are labeled, so empty parts count as distinct positions.

\begin{definition}[Maximin Share, \cite{Budish10}]
For an agent $i$, an integer $k \ge 1$, and a set $S \subseteq M$, the $k$-maximin share of agent $i$ with respect to $S$ is
$
\mu_i(k, S) = \max_{(P_1,\ldots,P_k) \in \Pi_k(S)} \min_{j \in [k]} v_i(P_j).
$
\end{definition}

When we work with a single valuation $v$, we write $\mu_v(k,S)$ for the corresponding quantity. Note that $\mu_v(1,S) = v(S)$ and $\mu_v(2,S) \le v(S)/2$.

\subsection{Fairness Notions}

\begin{definition}[$\alpha$-EFX, \cite{CaragiannisKMPSW2019}]
An allocation $X$ is $\alpha$-envy-free up to any good ($\alpha$-EFX) if, for any pair of agents $i,j \in N$ and any good $g \in X_j$, it holds that $v_i(X_i) \ge \alpha\, v_i(X_j \setminus \{g\})$.
\end{definition}

Note that the removal of every good is considered, including goods of zero value.

\begin{definition}[$\alpha$-PMMS, \cite{CaragiannisKMPSW2019}]
An allocation $X$ is $\alpha$-pairwise-maximin-share-fair ($\alpha$-PMMS) if, for any pair of agents $i,j \in N$, it holds that $v_i(X_i) \ge \alpha\, \mu_i(2, X_i \cup X_j)$.
\end{definition}

Whenever this inequality is violated for agents $i$ and $j$, we say that agent $i$ $\alpha$-PMMS-envies agent $j$. The \emph{PMMS factor} of an allocation $X$ is
\[
\alpha(X) = \min_{i \ne j \,:\, \mu_i(2, X_i \cup X_j) > 0} \frac{v_i(X_i)}{\mu_i(2, X_i \cup X_j)},
\]
and the \emph{optimal PMMS factor} of an instance $\mathcal{I}$ is $\alpha^\ast(\mathcal{I}) = \max_X \alpha(X)$.

\begin{definition}[$\alpha$-EPMMS, \cite{FeldmanFNP26}]
An allocation $X$ is epistemic $\alpha$-PMMS ($\alpha$-EPMMS) if for every $i \in N$ there exists an allocation $Y^i = (Y^i_1, \ldots, Y^i_n)$ such that $Y^i_i = X_i$ and $v_i(X_i) \ge \alpha\, \mu_i(2, X_i \cup Y^i_j)$ for all $j \in N$.
\end{definition}

The allocation $Y^i$ is called a \emph{certificate} of agent $i$ for the bundle $X_i$. Note that whether an agent $i$ is satisfied in an $\alpha$-EPMMS allocation depends only on her own bundle $X_i$. This motivates the following definition, which we use in Section~\ref{sec:epmms}.

\begin{definition}[Feasible Bundles]
\label{def:feasible}
Fix an instance with goods $M$ and $n$ agents, and a valuation $v$. A bundle $A \subseteq M$ is \emph{$\alpha$-feasible for $v$} if $M \setminus A$ admits a partition $(Y_1, \ldots, Y_{n-1}) \in \Pi_{n-1}(M \setminus A)$ such that $v(A) \ge \alpha\, \mu_v(2, A \cup Y_j)$ for every $j \in [n-1]$. Otherwise, $A$ is \emph{$\alpha$-rejected}. We denote by $EPMMS^\alpha_v(M,n)$ the family of $\alpha$-feasible bundles. For $n = 1$, the only feasible bundle is $M$.
\end{definition}

An allocation $X$ is $\alpha$-EPMMS if and only if $X_i\in EPMMS_{v_i}^\alpha(M,n)$ for every agent $i$. Each agent may use a different certificate. We call a bundle \emph{accepted} or \emph{rejected} by an agent according to whether it belongs to her feasible family. For EEFX, the analogous definition replaces each PMMS comparison by the EFX inequalities.

\begin{definition}[$\alpha$-EEFX, \cite{CaragiannisGRSV25}]
An allocation $X$ is epistemic $\alpha$-EFX ($\alpha$-EEFX) if for every $i \in N$ there exists an allocation $Y^i = (Y^i_1, \ldots, Y^i_n)$ such that $Y^i_i = X_i$ and $v_i(X_i) \ge \,   \alpha\, v_i(Y^i_j \setminus \{g\})$ for all $j \in N$.
\end{definition}

\begin{definition}[Identical-Ranking Instances]
    An instance has identical rankings (or is an
ordered instance) if there exists a common ordering of the goods $g_1, g_2, ..., g_m$ such that for every
agent $i \in N$, it holds that $v_i(g_1) \ge v_i(g_2) \ge ... \ge v_i(g_m)$.
\end{definition}

\begin{proposition}[Reduction to Identical Rankings, {\cite{FeldmanFNP26}}]
\label{prop:reduction_identical_rankings}
Fix $0<\alpha\le1$. If every additive instance with identical rankings admits an $\alpha$-EPMMS allocation, then every additive instance admits an $\alpha$-EPMMS allocation. Polynomial-time computability is preserved.
\end{proposition}

\begin{lemma}[Elementary Two-Way MMS Bounds]
\label{lem:mms_removal}
For disjoint bundles $A,B$,
\[
\mu_v(2,A\cup B)\le\frac{v(A)+v(B)}2,
\]
\end{lemma}
\begin{proof}
Since the valuations are additive, in every partition into two bundles, the smaller part is worth at most half the total. 
\end{proof}

We use the following graph-theoretic lemma, which
guarantees the existence of a matching whose matched
vertices on one side include all neighbors of the
matched vertices on the other side. We denote $N_G(S)$ the set of neighbors of a vertex set $S$ in $G$,

\begin{lemma}[Lemma 3.3 in \cite{AkramiN24}]
\label{lem:bipartite_matching}
Let $G=(A,B,E)$ be a bipartite graph with
$|A|=|B|\ge 1$. Suppose that some vertex in $A$
is adjacent to every vertex in $B$.
Then there exists a nonempty matching
$\{(a_1,b_1),\ldots,(a_k,b_k)\}$ such that
\[
N_G(\{b_1,\ldots,b_k\})=\{a_1,\ldots,a_k\}.
\]
\end{lemma}

\paragraph{The Leximin Solution.}
The leximin (lexicographic maximin) solution is a foundational concept in fair division. A leximin partition maximizes the
nondecreasingly sorted vector of bundle values in lexicographic
order. Its pairwise guarantee follows from the stronger GMMS
property for identical valuations~\cite{BarmanBKN2017}. We include
a short argument needed in our paper.

\begin{lemma}[Leximin partitions]
\label{lem:epmms_leximin}
Let $v$ be a valuation function, $S$ a finite set of
goods, and $k\ge1$. A leximin $k$-partition $(X_1,\ldots,X_k)$ of
$S$ satisfies
\[
 \min_{i\in[k]}v(X_i)=\mu_v(k,S),
 \qquad
 v(X_i)\ge\mu_v(2,X_i\cup X_j)
 \quad\text{for all distinct }i,j\in[k].
\]
\end{lemma}
\begin{proof}
There are finitely many labeled partitions, so a leximin
partition exists. Its minimum bundle value equals $\mu_v(k,S)$
by the definition of leximin.

Suppose that the pairwise inequality fails for some $i,j$. Without loss of generality assume that $v(X_i)=\min\{v(X_i),v(X_j)\}$. Then
$v(X_i)<\mu_v(2,X_i\cup X_j)$, so their union can be repartitioned
into two bundles both worth strictly more than $v(X_i)$. The other
bundle values remain unchanged. In the sorted vector, the
coordinates below $v(X_i)$ are unchanged, while the number of
coordinates equal to $v(X_i)$ decreases. This strictly improves the
vector, a contradiction.
\end{proof}

\section{Improved EPMMS Approximation via Lone Divider}
\label{sec:epmms}

In this section, we establish an improved approximation guarantee
of $2(\sqrt{2}-1)\approx 0.8284$ for EPMMS.

\begin{restatable}[Additive Valuations]{theorem}{thmepmms}
\label{thm:epmms}
Every instance with additive valuations admits a $2(\sqrt2-1)$-EPMMS allocation.
\end{restatable}

Our algorithm builds on the lone-divider approach of
Akrami and Rathi~\cite{AkramiN24}, which establishes
the existence of EEFX allocations for monotone valuations.

% We begin by reviewing their algorithm for monotone valuations.
% The algorithm proceeds iteratively. In each iteration, an arbitrary agent
% is selected to serve as a divider. The divider partitions the
% goods into as many bundles as there are agents, ensuring that each bundle is EEFX-feasible for her. The algorithm then constructs
% a bipartite graph with agents on one side and bundles on the
% other, where an edge connects an agent to a bundle if the
% bundle is EEFX-feasible for her. It finds a nonempty matching
% such that every unmatched agent rejects every matched bundle.
% Such a matching exists by Hall's theorem. The matched agents
% receive their bundles and are removed from the instance,
% along with their allocated goods. The process repeats with
% the remaining agents and goods until all agents receive a
% bundle, producing a complete EEFX allocation.

We first recall their algorithm. The algorithm proceeds
iteratively, with an arbitrary agent selected as the
\emph{divider} in each iteration. The divider partitions
the remaining goods into as many bundles as there are
remaining agents, ensuring that every bundle is
EEFX-feasible for her. The algorithm then constructs a
bipartite \emph{acceptance graph}, with agents on one side
and bundles on the other, where an agent is adjacent to
a bundle if the bundle is EEFX-feasible for her.
It finds a nonempty matching such that every unmatched
agent rejects every matched bundle. The existence of
such a matching follows from Hall's theorem.
Each matched agent receives her matched bundle, and
the matched agents and allocated goods are removed.
The process repeats until all agents have received a
bundle, yielding a complete EEFX allocation.

% The proof of EEFX relies on a \textbf{no-regret property}:
% after removing a bundle that is not EEFX-feasible for an
% agent, every EEFX-feasible bundle in the reduced instance
% remains feasible in the original instance.
% However, as shown in~\cite{FeldmanFNP26}, the analogous
% exact no-regret property fails for EPMMS. In particular,
% there is an instance with three agents and six goods in
% which, after removing an EPMMS-feasible bundle, a bundle
% that is EPMMS-feasible in the reduced instance is not
% EPMMS-feasible in the original instance.
% See Appendix XXX for a concrete example.

The correctness of this approach relies on a
\emph{no-regret property}: if a bundle rejected by
an agent is removed, then every bundle that is
EEFX-feasible for that agent in the reduced instance
remains EEFX-feasible in the original instance.
Unfortunately, the analogous exact no-regret property
does not hold for EPMMS. As shown
in~\cite{FeldmanFNP26}, there exists an instance with
three agents and six goods in which removing a bundle
can make a previously infeasible bundle EPMMS-feasible.
See Appendix \ref{app:exact_lone_divider} for a concrete example.

% To overcome the failure of the exact no-regret property, we introduce a variant of the no-regret property (given in Lemma~\ref{lem:epmms_completion}), and use it to obtain an
% approximation guarantee for EPMMS.

To overcome this difficulty, we establish an
\emph{approximate no-regret property} (given in Lemma~\ref{lem:epmms_completion}) that allows us
to adapt the lone-divider approach to EPMMS.

% Throughout this section, we use the approximation factor 
% \begin{equation}\label{eq:epmms_constants}
%     \gamma = 2(\sqrt{2}-1).
% \end{equation}
% We say that an agent $i$ \emph{accepts} a bundle $X$ if $X$ is
% $\gamma$-EPMMS-feasible for $i$ in the original instance; otherwise, we say that agent $i$ \emph{rejects}
% the bundle $X$.

Throughout this section, we fix the approximation factor to
\begin{equation}\label{eq:epmms_constants}
    \gamma = 2(\sqrt{2}-1).
\end{equation}
We say that an agent $i$ \emph{accepts} a bundle $X$
if $X$ is $\gamma$-EPMMS-feasible for $i$ in the
original instance, and \emph{rejects} it otherwise.

% Lemma~\ref{lem:epmms_completion} shows that, given a set of bundles, all of which are rejected by some agent $i$, then every leximin partition of the remaining goods (under agent $i$'s valuation) contains only bundles that she accepts with respect to the original instance.

Our key technical result, Lemma~\ref{lem:epmms_completion},
establishes the following approximate no-regret property:
if an agent rejects a collection of pairwise disjoint
bundles, then every bundle in a leximin partition of
the remaining goods, according to her valuation, is
accepted by her with respect to the original instance. This property enables us to apply the lone-divider
framework while maintaining approximate EPMMS
feasibility throughout the algorithm.

% To overcome the failure of the exact no-regret property, we establish an approximate no-regret lemma (Lemma~\ref{lem:epmms_completion}). 

\paragraph{Overview of the algorithm and proof.}
Our algorithm, presented as Algorithm~\ref{alg:epmms},
follows the iterative lone-divider framework.
In each iteration, an arbitrary remaining agent is selected as the divider. She partitions the remaining goods into a leximin partition, with one bundle for each remaining agent. By
Lemma~\ref{lem:epmms_leximin}, this partition also satisfies PMMS with respect to the divider's valuation.

We then construct the acceptance graph $G$, whose vertices correspond to the remaining agents and the bundles in the partition. An agent $i$ is adjacent to a bundle $Y_j$ if and only if she accepts it,
that is,
\[
    Y_j \in EPMMS^\gamma_{v_i}(M,N).
\]
Importantly, acceptance is always evaluated with
respect to the original instance.

Next, we find a nonempty matching
$\{(i_1,Y_{j_1}),\ldots,(i_t,Y_{j_t})\}$
such that every unmatched agent rejects every
matched bundle. Formally, the matching satisfies
\[
    N_G(\{Y_{j_1},\ldots,Y_{j_t}\})
    =\{i_1,\ldots,i_t\},
\]
where $N_G(S)$ denotes the set of neighbors of
$S$ in $G$.
The existence of such a matching is guaranteed by Lemma~\ref{lem:bipartite_matching}, since the divider accepts every bundle in her leximin partition.

We allocate the matched bundles to their corresponding agents and remove these agents and goods from the instance. By construction, every allocated bundle is accepted by its recipient, while every remaining
agent rejects all previously allocated bundles.
Lemma~\ref{lem:epmms_completion} therefore guarantees that, in the next iteration, the divider again accepts every bundle in her leximin partition. This maintains the conditions needed to find a nonempty matching
in every iteration.

Since at least one agent is allocated a bundle in each iteration, the algorithm terminates after at most $n$ iterations. All agents receive accepted bundles, and all goods are allocated, yielding a complete $\gamma$-EPMMS allocation.

% \paragraph{An overview of our algorithm and proof.}
% We start by giving a description of our algorithm, presented as Algorithm~\ref{alg:epmms}. 
% The algorithm follows an iterative approach, similarly to the EEFX algorithm. In each iteration, we select an arbitrary agent to serve as the divider, who gives a leximin partition (according to her valuation) of the remaining goods, which, by Lemma~\ref{lem:epmms_leximin}, is also PMMS. As in the EEFX algorithm, we construct an acceptance graph $G$, where agents are connected to bundles they accept. Formally, for each agent $i$ and bundle $Y_j$ in the partition, an edge $(i,Y_j)$ belongs to $G$ if and only if $Y_j\in EPMMS^\gamma_{v_i}(M,N)$.

% We then find a nonempty matching $\{(i_1,Y_{j_1}),\ldots,(i_t,Y_{j_t})\}$ such that every unmatched agent rejects every matched bundle. Formally, letting $N_G(S)$ denote the set of neighbors of a vertex set $S$ in $G$, the matching satisfies $N_G(\{Y_{j_1},\ldots,Y_{j_t}\})=\{i_1,\ldots,i_t\}$.
% Lemma~\ref{lem:bipartite_matching} shows that such a matching must exist. We then allocate each matched bundle to its corresponding agent and remove the matched agents and their allocated goods. The process repeats with the remaining agents and goods, until all goods are allocated. By Lemma~\ref{lem:epmms_completion}, the next divider's leximin partition again contains only bundles she accepts, allowing the process to continue. Since at least one agent receives a bundle in each iteration, the algorithm terminates with a complete $\gamma$-EPMMS allocation.

\begin{algorithm}[t]
\caption{$\mathsf{ALG}(N,M,(v_i)_{i\in N})$}
\label{alg:epmms}
\KwIn{An instance with additive valuations.}
\KwOut{A $\gamma$-EPMMS allocation.}

$N'\gets N$ \tcp*{Unassigned agents}
$M'\gets M$ \tcp*{Unassigned goods}

\While{$N'\neq\emptyset$}{
    $n'\gets |N'|$\;
    Choose an agent $i\in N'$
    \tcp*{Agent $i$ serves as the divider}
    $(Y_1,\ldots,Y_{n'})\gets$
    a leximin $n'$-partition of $M'$ under $v_i$\;
    $G\gets$ the acceptance graph of
    $(Y_1,\ldots,Y_{n'})$\;
    Choose a matching
    $\{(i_1,Y_{j_1}),\ldots,(i_t,Y_{j_t})\}$
    in $G$, $t\ge1$, such that
    $N_G(\{Y_{j_1},\ldots,Y_{j_t}\}) 
    =\{i_1,\ldots,i_t\}$\; \tcp*{Such a matching exists by Lemma~\ref{lem:bipartite_matching}}
    \For{$\ell=1,\ldots,t$}{
        $X_{i_\ell}\gets Y_{j_\ell}$\ \tcp*{Assign bundles to agents according to the matching }
    }
    $N'\gets N'\setminus\{i_1,\ldots,i_t\}$\;
    $M'\gets M'\setminus
    \bigcup_{\ell=1}^{t}Y_{j_\ell}$\;
}
\Return $(X_i)_{i\in N}$\;
\end{algorithm}

\subsection{The No-Regret Lemma}

In this section we prove the approximate no-regret lemma.

% , showing that if an agent rejects all previously allocated bundles, then every leximin partition of the remaining goods contains only bundles that she accepts with respect to the original instance.

The following lemma will be useful in the proof.

% We first present a lemma that provides a useful bound on the maximin share of the union of two bundles, which we will use to establish the approximate no-regret property.
\begin{lemma}
\label{eq:epmms_value_comparison}
Let $v$ be a nonnegative additive valuation, and let
$A,B$ be two disjoint bundles.
If $v(A)\le\sqrt{2}\,v(B)$, then
\[
    \gamma\,\mu_v(2,A\cup B)\le v(B).
\]
\end{lemma}

\begin{proof}
It holds that
\[  \gamma\,\mu_v(2,A\cup B) \le \gamma\,\frac{v(A)+v(B)}{2} \le 2(\sqrt{2} - 1)  \,\frac{\sqrt{2}+1}{2}\,v(B) =v(B),
\]
% \[
% \begin{aligned}
%     \gamma\,\mu_v(2,A\cup B)
%     &\le \gamma\,\frac{v(A)+v(B)}{2}\\
%     &\le 2(\sqrt{2} - 1)  \,\frac{\sqrt{2}+1}{2}\,v(B)\\
%     &=v(B)
% \end{aligned}
% \]
where the first inequality follows by Lemma~\ref{lem:mms_removal}, and the second inequality follows by substituting $\gamma$ and the condition in the lemma. 
\end{proof}
We are now ready to present and prove our no-regret lemma.
\begin{lemma}[No-regret]
\label{lem:epmms_completion}
Fix a valuation $v$ on $M$ and an integer
$n\ge 2$. Let $0\le k<n$, and let
$X_1,\ldots,X_k\subseteq M$ be pairwise disjoint
bundles such that $X_j \notin EPMMS_v^\gamma(M,n)$ for every $1\le j \le k$. Set
\[
S=M\setminus\bigcup_{j=1}^k X_j.
\]
Let $(Y_1,\ldots,Y_{n-k})$ be a leximin
$(n-k)$-partition of $S$. Then $Y_i \in EPMMS_v^\gamma(M,n)$ for every $1\le i \le n-k$
\end{lemma}

\begin{proof}
Let $1\le i \le n-k$.
We show that
$Y_i\in EPMMS_v^\gamma(M,n)$. Consider the following partition: 
\[
\{X_1, ..., X_k\} \cup \{Y_1,..., Y_{i - 1},Y_{i + 1},... Y_{n-k}\} 
\]
as a certificate for $Y_{i}$.
By Lemma~\ref{lem:epmms_leximin}, $v(Y_i) \ge \mu_v(2, Y_i\cup Y_{\ell})$ for every $1\le \ell \le n-k$.
If $k=0$, the partition itself provides an
exact EPMMS certificate.
Hence, suppose that $k\ge1$.
 It remains to show that $ \gamma \mu_v(2, Y_i\cup X_{j}) \le v(Y_i) $ for every $1\le j \le k$.
 
Let
\[
y_{\min}=\min_{\ell\in[n-k]}v(Y_\ell),
\qquad
x_{\max}=\max_{j\in[k]}v(X_j).
\]
Without loss of generality, assume that
$v(Y_1)=y_{\min}$. Let $\hat{X}$ be such that $v(\hat{X}) = x_{\max}$.

We first observe that for every $1\le \ell \le n -k $, $Y_\ell$ either
has value at most $2y_{\min}$ or contains
at most one non-zero-valued item.
Assume towards contradiction that
$v(Y_\ell)>2y_{\min}$ and that $Y_\ell$
contains at least two non-zero-valued goods.
Let $g$ be a least-valued positive good in
$Y_\ell$. Then
\[
v(Y_\ell\setminus\{g\})
\ge \frac{v(Y_\ell)}{2}>y_{\min},
\quad \mbox{and} \quad
v(Y_1\cup\{g\})>y_{\min}.
\]
The bundles $Y_\ell\setminus\{g\}$ and $Y_1\cup\{g\}$ form a partition of
$Y_1\cup Y_\ell$ into two bundles, thus
\[
\mu_v(2,Y_1\cup Y_\ell)> y_{\min}.
\]
This contradicts the fact that $(Y_1,..., Y_{n-k})$ is a leximin partition (Lemma~\ref{lem:epmms_leximin}).

We next claim that
$y_{\min}\ge x_{\max}/\sqrt{2}$.
Assume towards contradiction that
$y_{\min}<x_{\max}/\sqrt{2}$.
\\
We now show that $\hat{X}\in EPMMS_v^\gamma(M,n)$,
contradicting the assumption that $\hat{X}$
is rejected.
\\
Consider the following certificate for $\hat{X}$:
\[
\{Y_1,\ldots,Y_{n-k}\}
\cup
\{X_1,..., X_{k-1}\}.
\]
We show that it is a $\gamma$-EPMMS
certificate for $\hat{X}$.

Consider any bundle $A$ in the certificate.
If $A$ contains at most one positive-valued
good, then
\[
\mu_v(2,\hat{X}\cup A)\le v(\hat{X}).
\]
If $A=Y_\ell$ for some $1\le \ell \le n-k$, the observation
above implies that $v(A)\le 2y_{\min}$, thus,
\[
v(A)\le 2y_{\min}
<\sqrt{2}\,x_{\max}
=\sqrt{2}\,v(\hat{X}).
\]
If $A = X_{\ell}$ for some $1 \le \ell \le k-1$,
then
\[
v(A)\le x_{\max}
\le\sqrt{2}\,v(\hat{X}).
\]
Thus, by Lemma~\ref{eq:epmms_value_comparison},
every such bundle satisfies
\[
\gamma\,\mu_v(2,\hat{X}\cup A)\le v(\hat{X}).
\]
Therefore, this partition is a
$\gamma$-EPMMS certificate for $\hat{X}$,
contradicting $\hat{X}\notin EPMMS_v^\gamma(M,n)$.

We conclude that
\[
\frac{x_{\max}}{\sqrt{2}} \le y_{\min}.
\]

Finally, we have
\[
v(X_j)\le x_{\max}
\le\sqrt{2}\,y_{\min}
\le\sqrt{2}\,v(Y_i).
\]
Therefore, by Lemma~\ref{eq:epmms_value_comparison},
\[
\gamma\,\mu_v(2,Y_i\cup X_j)
\le v(Y_i).
\]

\end{proof}

\subsection{Proof of the Main Theorem}

We are now ready to prove our main theorem.

\begin{proof}[Proof of Theorem~\ref{thm:epmms}]
For $n=1$, assigning all goods to the single agent proves
the claim. Suppose that $n\ge2$, and consider
Algorithm~\ref{alg:epmms}.

We maintain the following invariant at the beginning of
every iteration of the while loop:
\begin{align*}
    X_i&\in EPMMS_{v_i}^{\gamma}(M,n)
    &&\text{for every }i\in N\setminus N',\\
    X_i&\notin EPMMS_{v_j}^{\gamma}(M,n)
    &&\text{for every }j\in N'
      \text{ and }i\in N\setminus N'.
\end{align*}
Recall that $N'$ and $M'$ denote the sets of unallocated
agents and goods, respectively, and that
$(X_i)_{i\in N\setminus N'}$ are the previously allocated
bundles.
Initially, the invariant holds trivially, since $N'=N$ and
$M'=M$.

Consider an iteration with $N'\neq\emptyset$, and let
$i\in N'$ be the divider. By the invariant, the $n-n'$
previously allocated bundles are all rejected by $i$.
By Lemma~\ref{lem:epmms_completion}, every bundle in
the leximin partition $(Y_1,\ldots,Y_{n'})$ belongs to
$EPMMS_{v_i}^{\gamma}(M,n)$.
Hence, $i$ is adjacent to every bundle vertex in $G$,
and Lemma~\ref{lem:bipartite_matching} guarantees the existence
of the required nonempty matching.

Each matched agent receives an accepted bundle, so
the first condition of the invariant is preserved.

Moreover, the matching satisfies
\[
    N_G(\{Y_{j_1},\ldots,Y_{j_t}\})
    =\{i_1,\ldots,i_t\},
\]
% Since accept/reject relations are with respect to the original instance. This ensures that every unmatched agent reject every previously allocated bundle.
which ensures that every unmatched agent rejects every newly
allocated bundle.
 Moreover, previously allocated bundles are also
rejected by these agents, since acceptance is
evaluated with respect to the original instance.

Since the matching is nonempty, at least one agent is
removed from $N'$ in each iteration. Thus, the algorithm
terminates after at most $n$ iterations.

At termination, all goods are allocated since in the final iteration, the number of bundles equals the number of agents.

By the invariant, every agent receives a bundle that is $\gamma$-EPMMS feasible for her.
Hence, the resulting allocation is a
$\gamma$-EPMMS allocation.
\end{proof}

\begin{remark}
\label{rem:epmms_computation}
This result improves the $4/5$-EPMMS guarantee
of~\cite{FeldmanFNP26}. However, the previous $4/5$ approximation runs in polynomial time while our result is only existential, since finding a leximin partition
is NP-hard even for additive valuations~\cite{PlautR17}.
\end{remark}

\subsection{Tightness of the No-Regret Lemma}
\label{sec:epmms_tightness}

In this section we show that $\gamma=2(\sqrt2-1)$ is the largest
factor for which the no-regret property of
Lemma~\ref{lem:epmms_completion} holds.

\begin{restatable}[Tightness of No-Regret]{theorem}{thmcompletiontight}
\label{thm:completion_tight}
There exist a valuation $v$ over six goods $M$,
and a bundle $Y \subseteq M$ such that for every $\alpha\in(\gamma,1]$, $Y \notin EPMMS^{\alpha}_v(M,3)$ but
$M \setminus Y$ cannot be partitioned into two bundles that are both in $ EPMMS^{\alpha}_v(M,3)$.
\end{restatable}

\begin{proof}
Consider an instance with $n=3$ agents, and six goods, where
\[
 M=\{u_1,u_2,u_3,a,b,c\},
 \qquad
 Y=\{a,b,c\}.
\]
Let $v$ be a valuation, given by the following table.
\begin{center}
\begin{tabular}{c|cccccc}
\toprule
Good & $u_1$ & $u_2$ & $u_3$ & $a$ & $b$ & $c$\\
\midrule
Value under $v$ & $1$ & $1$ & $1$ & $\frac{\sqrt2-1}{2}$ & $1/2$ & $\frac{\sqrt2}{2}$\\
\bottomrule
\end{tabular}
\end{center}
% Notice that
% \begin{equation}\label{eq:epmms_tight_ratios}
%  \frac1{1+t} = \frac{2}{\sqrt{2} +1}
%  =\frac{2(\sqrt{2} -1)}{(\sqrt{2} +1)(\sqrt{2} -1)}
%  =2(\sqrt2-1)=\gamma.
% \end{equation}
We refer to goods $u_1, u_2, u_3$ as {\em unit goods} (as their value is $1$). Fix any $\alpha\in(\gamma,1]$.
Throughout the proof, feasibility means membership in
$ EPMMS_v^\alpha(M,3)$.

First, we show that $Y$ is infeasible. Indeed, every partition of
$M\setminus Y=\{u_1,u_2,u_3\}$ into two parts has a part
containing at least two unit goods, without loss of generality goods $u_1,u_2$.
The partition
$
 \{\{u_1,c\},\{u_2,a,b\}\}
$
of $\{u_1,u_2\}\cup Y$ has both parts worth $1+\frac{\sqrt2}{2}$.
This gives
$
 \mu_v(2,\{u_1,u_2\}\cup Y)\ge1+\frac{\sqrt2}{2}.
$
Therefore,
\[
\alpha\,\mu_v(2,Y\cup \{u_1,u_2\}) 
\ge\alpha\left(1+\frac{\sqrt2}{2}\right)
>\gamma\left(1+\frac{\sqrt2}{2}\right) = \sqrt{2}
=v(Y),
\]
where the equality holds by substituting the value of $\gamma$, and the preceding inequality follows by $\alpha>\gamma$.
Thus, $Y \notin EPMMS^{\alpha}_v(M,3)$.

Next, we show that $M \setminus Y$ cannot be partitioned into two bundles that are both in $ EPMMS^{\alpha}_v(M,3)$.
Removing $Y$ leaves three unit goods. Every partition of these
goods into two bundles contains a unit singleton or an empty
bundle.
We show that every unit singleton is infeasible. By
symmetry, it suffices to consider $\{u_1\}$. Every partition
of $M\setminus\{u_1\}$ into two parts has a part $Z$ containing
at least three goods. Since $a,b,c$ are the three least-valued
goods in $M\setminus\{u_1\}$, the values of any three goods in
$Z$, sorted in nondecreasing order, componentwise dominate
those of $a,b,c$. Increasing individual values or adding goods
cannot decrease the maximin guarantee. Therefore,
\[
 \mu_v(2,\{u_1\}\cup Z)
 \ge\mu_v(2,\{u_1,a,b,c\})
 \ge\frac{\sqrt{2}+1}{2},
\]
where the last inequality follows from the partition
$
 \{\{u_1,a\},\{b,c\}\},
$
whose two parts both have value $\frac{\sqrt{2}+1}{2}$. Hence
\[
 \alpha\,\mu_v(2,\{u_1\}\cup Z)
 \ge\alpha\frac{\sqrt{2}+1}{2}
 >\gamma\frac{\sqrt{2} +1}{2}
 =1=v(\{u_1\}),
\]
where the equality holds by substituting the value of $\gamma$, and the preceding inequality follows by $\alpha>\gamma$.
Thus, no unit singleton is feasible.
We conclude that $M\setminus Y$ cannot be partitioned into two feasible
bundles.
\end{proof}

\section{Beyond \texorpdfstring{$4/5$}{4/5}-PMMS under Identical Rankings}
\label{sec:ordered_pmms}

\citet{FeldmanFNP26} showed that, for additive valuations
with identical rankings, Envy Cycle Elimination can compute an allocation
that is both $4/5$-PMMS and EFX. In this section, we show that by allowing
an approximation to EFX, we can improve the PMMS guarantee from $4/5$
to approximately $0.8091$.

\begin{restatable}[PMMS under Identical Rankings]{theorem}{thmorderedpmms}
\label{thm:ordered_pmms}
Every instance with additive valuations and identical rankings
admits an allocation that is simultaneously $\alpha^*$-PMMS
and $\beta'$-EFX, where
\[
    \alpha^* = \frac{16-2\sqrt{19}}{9} \approx 0.8091,
    \qquad
    \beta' = \frac{2\sqrt{19}-4}{5} \approx 0.9436.
\]

More generally, for every $\beta\in[\beta',1]$, such an instance
admits an allocation that is simultaneously $\beta$-EFX
and $\alpha(\beta)$-PMMS, where $\alpha(\beta)=\frac{4}{4+\beta}$.

In both cases, such an allocation can be computed in polynomial time.
\end{restatable}
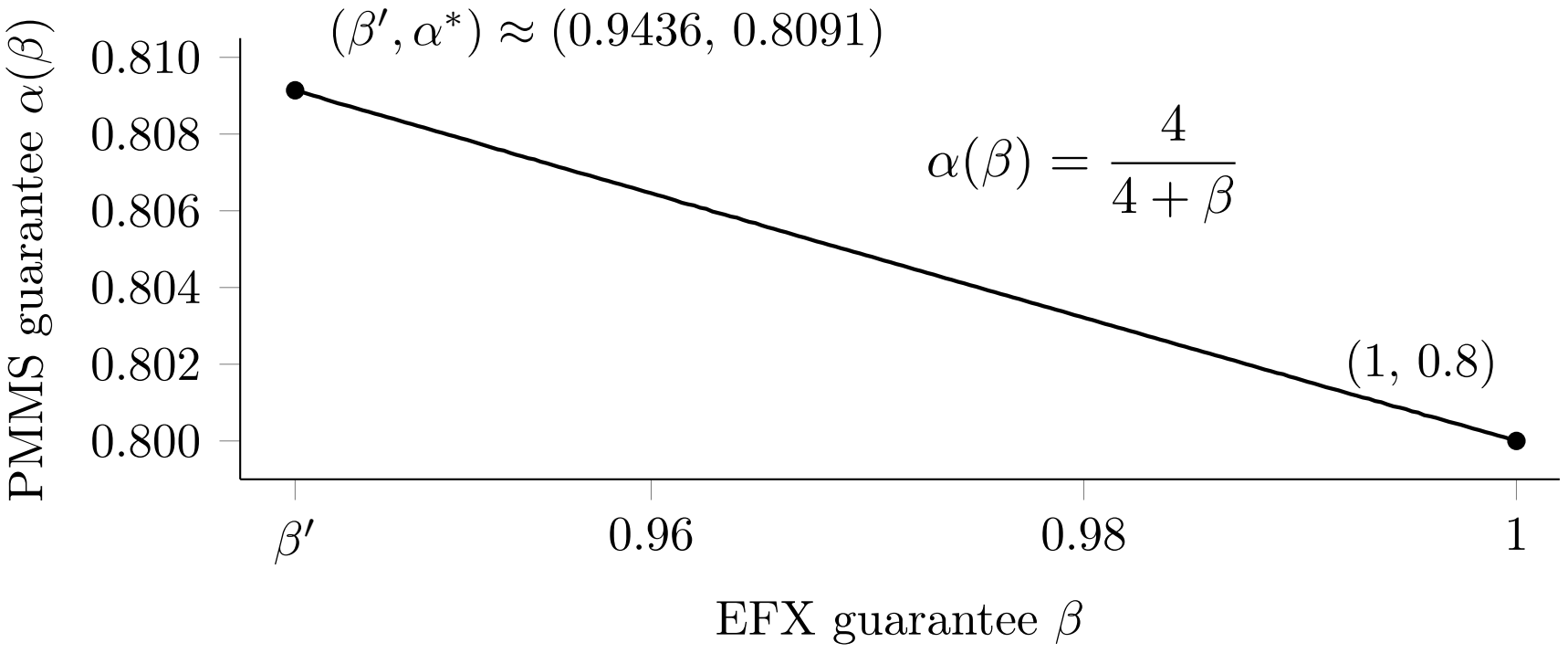
\begin{figure}[htbp]
\centering
\begin{tikzpicture}
\pgfmathsetmacro{\betaprime}{(2*sqrt(19)-4)/5}
\pgfmathsetmacro{\alphastar}{4/(4+\betaprime)}
\begin{axis}[
width=0.70\linewidth,
  height=0.30\linewidth,
  axis lines=left,
  axis line style={-},
  xmin=0.941, xmax=1.002,
  ymin=0.799, ymax=0.8105,
  xlabel={EFX guarantee $\beta$},
  ylabel={PMMS guarantee $\alpha(\beta)$},
  xtick={\betaprime,0.96,0.98,1},
  xticklabels={$\beta'$,0.96,0.98,1},
  ytick={0.800,0.802,0.804,0.806,0.808,0.810},
  yticklabel style={/pgf/number format/fixed,
                    /pgf/number format/precision=3,
                    /pgf/number format/zerofill},
  tick align=outside,
  tick label style={font=\small},
  label style={font=\small},
  clip=false,
]
\addplot[black, thick, domain=\betaprime:1, samples=200]
  {4/(4+x)};
\addplot[black, only marks, mark=*, mark size=1.7pt]
  coordinates {(\betaprime,\alphastar) (1,0.8)};
\node[anchor=south west, font=\small, xshift=3pt, yshift=3pt]
  at (axis cs:\betaprime,\alphastar)
  {$(\beta',\alpha^*)\approx(0.9436,\,0.8091)$};
\node[anchor=south east, font=\small, yshift=7pt]
  at (axis cs:1,0.8) {$(1,\,0.8)$};
\node at (axis cs:0.980,0.8072)
  {$\displaystyle\alpha(\beta)=\frac{4}{4+\beta}$};
\end{axis}
\end{tikzpicture}
\caption{The tradeoff between PMMS and EFX guarantees, given in Theorem~\ref{thm:ordered_pmms}.
For each value of $beta$ shown, the algorithm guarantees $\beta$-EFX, and a PMMS factor of $\alpha(\beta)=4/(4+\beta)$-PMMS. In particular, as $\beta$ increases from $\beta'$ to $1$, $\alpha(\beta)$ decreases from $\alpha^*$ to $4/5$. Note that the dependence is not linear, and only seems so due to the small range of values.}
\label{fig:pmms-efx-tradeoff}
\end{figure}

Figure~\ref{fig:pmms-efx-tradeoff} illustrates the tradeoff in
Theorem~\ref{thm:ordered_pmms}. Fix a common ranking $g_1,\ldots,g_m$,
so that $v_i(g_1)\ge\cdots\ge v_i(g_m)$ for every $i\in N$.
Our algorithm consists of two phases. In the first phase, each agent
receives either one of the highest-ranked goods or a symmetric pair of goods.
The resulting partial allocation is EFX and PMMS, and every agent values
her bundle at least twice as much as any remaining good.

In the second phase, we use \emph{multiplicative envy-cycle elimination}
to allocate the remaining goods in the common order. For a partial
allocation $X$, the $\beta$-envy graph has an edge from agent $i$ to
agent $j$ precisely when $i$ $\beta$-envies $j$, that is, when
$v_i(X_i)<\beta v_i(X_j)$. Before allocating each good, we eliminate
directed cycles in this graph. Each agent on a cycle receives the bundle
she points to, which she values at more than $1/\beta$ times the value
of her previous bundle. Once the graph is acyclic, we give the next good
to a source, an agent whom no other agent $\beta$-envies.

\subsection{Initialization}

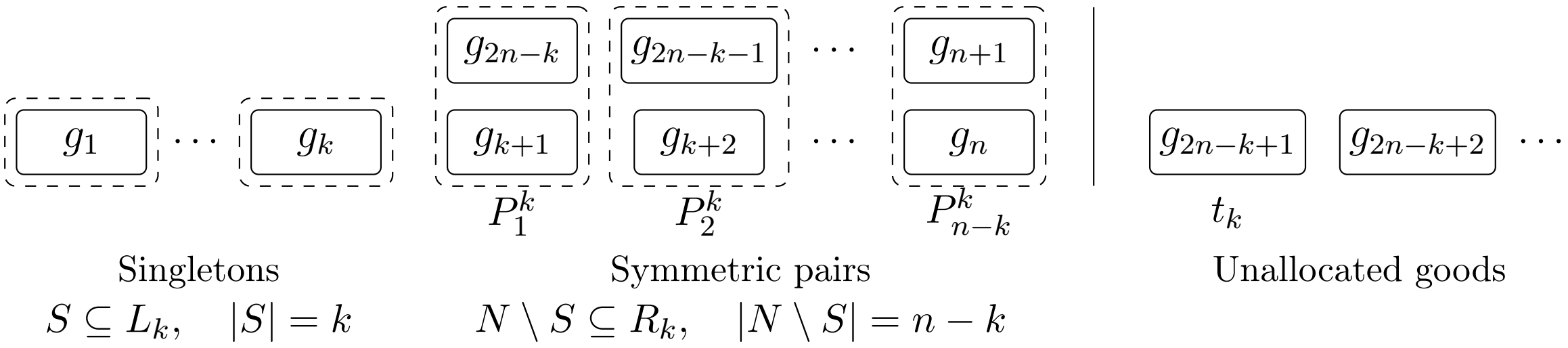
\begin{figure}[htbp]
\centering
\resizebox{0.97\linewidth}{!}{%
\begin{tikzpicture}[
  good/.style={draw, rounded corners=2pt, minimum width=1.25cm,
               minimum height=.62cm, inner sep=2.5pt, font=\large},
  bundle/.style={draw, dashed, rounded corners=3pt, inner sep=3pt},
  group label/.style={font=\small\mdseries}
]
% Singletons.
\node[good] (sfirst) at (0,0) {$g_1$};
\node at (1.13,0) {$\cdots$};
\node[good] (slast) at (2.26,0) {$g_k$};
\foreach \s in {sfirst,slast}
  \node[bundle,fit=(\s)] {};

% Each column contains a symmetric pair. The smaller index is below.
\foreach \x/\lowerindex/\upperindex/\pairindex in
  {4.15/{k+1}/{2n-k}/1,5.95/{k+2}/{2n-k-1}/2,8.55/n/{n+1}/{n-k}} {
  \node[good] (lower) at (\x,0) {$g_{\lowerindex}$};
  \node[good] (upper) at (\x,.88) {$g_{\upperindex}$};
  \node[bundle,fit=(lower)(upper)] {};
  \node at (\x,-.68) {$P_{\pairindex}^k$};
}
\foreach \y in {0,.88}
  \node at (7.28,\y) {$\cdots$};

% Goods to the right of the divider are unallocated.
\draw (9.75,-.42) -- (9.75,1.30);
\node[good] at (11.04,0) {$g_{2n-k+1}$};
\node at (11.04,-.68) {$t_k$};
\node[good] at (12.87,0) {$g_{2n-k+2}$};
\node at (14.09,0) {$\cdots$};

\node[group label] at (1.13,-1.25) {Singletons};
\node[group label] at (6.35,-1.25) {Symmetric pairs};
\node[group label] at (12.31,-1.25) {Unallocated goods};
\node at (1.13,-1.73) {$S\subseteq L_k,\quad |S|=k$};
\node at (6.35,-1.73) {$N\setminus S\subseteq R_k,\quad |N\setminus S|=n-k$};
\end{tikzpicture}%
}
\caption{The $k$ singletons and $n-k$ symmetric pairs in the initial allocation.
Each dashed outline encloses one bundle. The agents in $S$ receive the singletons,
and the remaining agents receive the symmetric pairs.}
\label{fig:initialization}
\end{figure}

We begin by constructing our partial allocation. If necessary, we add
zero-valued goods at the end of the common ranking so that $m\ge 2n+1$.
This ensures that the first remaining good $t_k$ defined below exists
for every $k$, including $k=0$. We remove these padding goods after all
goods have been allocated.
For each $k\in\{0,\ldots,n-1\}$, we form the $k$ singletons and $n-k$ pairs
shown in Figure~\ref{fig:initialization}.
\[
 \{g_1\},\ldots,\{g_k\},
 \qquad
 P_j^k=\{g_{k+j},g_{2n-k+1-j}\}
       \quad(1\le j\le n-k).
\]
These bundles cover the first $2n-k$ goods. Within the sequence $g_{k+1},\ldots,g_{2n-k}$, we pair the
highest-ranked good with the lowest-ranked good, the second-highest
with the second-lowest, and so on. We call these \emph{symmetric pairs} because the indices
of the two goods in each pair sum to $2n+1$. Let $t_k=g_{2n-k+1}$ be the first remaining good.

\begin{lemma}[Initialization]\label{lem:seed}
For some $k\in\{0,\ldots,n-1\}$, the bundles described above can be
assigned to the agents in polynomial time so that the resulting partial
allocation is EFX and PMMS, and every agent $i$ receives a bundle
worth at least $2v_i(t_k)$.
\end{lemma}

\begin{proof}
For each $k$, let $R_k$ be the set of agents who value every pair at
least as much as $g_{k+1}$. That is,
\[
 R_k=\{i\in N: v_i(P_j^k)\ge v_i(g_{k+1})
               \text{ for every }1\le j\le n-k\}.
\]
Choose the smallest $k$ such that $|R_k|\ge n-k$. When $k=n-1$,
the only pair is $\{g_n,g_{n+1}\}$, which every agent values at
least as much as $g_n = g_{k+1}$. Hence $|R_{n-1}|=n$, so such a $k$ exists.
If $k=0$, every agent belongs to $R_0$, and we assign the pairs
arbitrarily.

Suppose that $k>0$. We show that we can assign the $k$ singletons to
agents in
\[
 L_k=\{i\in N:v_i(g_k)\ge 2v_i(t_k)\}
\]
and the $n-k$ pairs to agents in $R_k$.
By the choice of $k$, we have $|R_{k-1}|<n-k+1$, so at least $k$
agents lie outside $R_{k-1}$. For each such agent $i$, there is a
pair $P_j^{k-1}$ for which $v_i(g_k)>v_i(P_j^{k-1})$. Each good in
this pair ranks at least as high as $t_k$. Hence,
\[
 v_i(g_k)>v_i(P_j^{k-1})\ge 2v_i(t_k).
\]
Thus $N\setminus R_{k-1}\subseteq L_k$, and in particular $|L_k|\ge k$.

Furthermore, every agent outside $R_k$ belongs to $L_k$. Indeed, if
$i\notin R_k$, then for some $j$,
\[
 v_i(g_k)\ge v_i(g_{k+1})>v_i(P_j^k)\ge 2v_i(t_k).
\]
Since $|N\setminus R_k|\le k$, we can choose $k$ agents from $L_k$
who include all agents outside $R_k$. We assign the singletons to
these agents in arbitrary order. All remaining agents belong to $R_k$,
and we assign the pairs to them in arbitrary order.
Let $i\in N$ be an agent, and let $X_i$ be her initial bundle.
We first show that $v_i(X_i)\ge 2v_i(t_k)$. If $X_i$ is a singleton,
then $i\in L_k$ and $X_i=\{g_r\}$ for some $r\le k$. Thus,
\[
    v_i(X_i)=v_i(g_r)\ge v_i(g_k)\ge 2v_i(t_k).
\]
If $X_i$ is a pair, both of its goods precede $t_k$ in the common
ranking. Each is worth at least $v_i(t_k)$ to $i$, so
$v_i(X_i)\ge 2v_i(t_k)$.

We next show that the partial allocation is EFX. Fix another agent
$j\ne i$. If $X_j$ is a singleton, removing its only good leaves the
empty bundle. Suppose that $X_j$ is a pair. If $X_i$ is a singleton,
its good precedes both goods of $X_j$ in the common ranking. If $X_i$
is a pair, then $i\in R_k$ and $v_i(X_i)\ge v_i(g_{k+1})$ (recall that 
$g_{k+1}$ is the highest-ranked good in any pair). In either case,
each good in $X_j$ is worth at most $v_i(X_i)$ to $i$, as required.

Finally, we show that the partial allocation is PMMS. Consider any
partition $(A,B)$ of $X_i\cup X_j$ into two bundles. It suffices to show
that $\min\{v_i(A),v_i(B)\}\le v_i(X_i)$. If $X_j$ is a singleton,
the bundle that does not contain its only good is a subset of $X_i$,
so the claim follows. If $X_i$ is a singleton and $X_j$ is a pair,
the good in $X_i$ ranks at least as high as each of the other two
goods. Since one of $A$ and $B$ contains at most one good, the claim
again follows.

It remains to consider the case where $X_i$ and $X_j$ are both pairs.
Every good in $X_i\cup X_j$ is worth at most $v_i(X_i)$ to $i$:
for a good in $X_i$ this follows by nonnegativity, and for a good
in $X_j$ it follows by EFX. Thus, if one of $A$ and $B$ contains at
most one good, we are done. Suppose that each bundle contains two goods. If the partition consists
of the two original pairs, one of its bundles is $X_i$. Otherwise, the
lowest-ranked good is paired with one of the two middle goods. Since the original pairs
are symmetric, one contains the highest- and lowest-ranked goods, and
the other contains the two middle goods. Thus, this new pair can be obtained
from either original pair by replacing one good with a lower-ranked good.
Hence, agent $i$ values this pair at most $v_i(X_i)$.

We have shown that $\mu_i(2,X_i\cup X_j)\le v_i(X_i)$ for every
$i,j\in N$ with $i\ne j$, so the partial allocation is PMMS. 

Finally, to see that this assignment can be computed in polynomial time, note that $k$ can be found by checking at most $n$ options, and for each option checking at most $n$
pairs per agent
\end{proof}

\subsection{Multiplicative Envy-Cycle Elimination}

Fix $\beta\in[2/3,1]$. Algorithm~\ref{alg:mult_envy_cycles}, given below,
starts from the partial allocation of Lemma~\ref{lem:seed} and iteratively
allocates the remaining goods in the common order. In each iteration,
it eliminates cycles in the $\beta$-envy graph until the graph is
acyclic, then assigns the next good to a source.

For a partial allocation $X$, the $\beta$-envy graph $G_\beta(X)$ has
the agents as its vertices. It contains a directed edge from $i$ to $j$
if $i$ $\beta$-envies $j$, that is, if $v_i(X_i)<\beta v_i(X_j)$.
For $\beta<1$, $\beta$-envy is stronger than envy, since an agent who
$\beta$-envies another agent also envies her. The $\beta$-EFX guarantee
is weaker than EFX, since every EFX allocation is also $\beta$-EFX.
At $\beta=1$, the two notions reduce to envy and EFX, respectively.
Before returning the final allocation \(X\), the algorithm removes any zero-valued goods added during initialization.

\begin{algorithm}[htbp]
\caption{Multiplicative Envy-Cycle Elimination}
\label{alg:mult_envy_cycles}
\KwIn{An instance with goods $M$ in common ranking order and $\beta\in[2/3,1]$.}
\KwOut{A complete $\beta$-EFX and $\alpha(\beta)$-PMMS allocation.}
Initialize $X$ as in Lemma~\ref{lem:seed}\;
\For{each remaining good $g$, in the common order}{
  \While{$G_\beta(X)$ contains a directed cycle $i_1\to\cdots\to i_\ell\to i_1$}{
    $(X_{i_1},\ldots,X_{i_\ell})\gets(X_{i_2},\ldots,X_{i_\ell},X_{i_1})$\;\label{line:ordered_rotate}
  }
  Choose $s\in N$ with $v_i(X_i)\ge\beta v_i(X_s)$ for every $i\in N$\;
  $X_s\gets X_s\cup\{g\}$\;\label{line:ordered_add}
}
Remove the padding goods and \Return $X$\;
\end{algorithm}

\begin{lemma}\label{lem:invariants}
Throughout Algorithm~\ref{alg:mult_envy_cycles}, the allocation is
$\beta$-EFX and each agent's value for her own bundle is nondecreasing.
\end{lemma}
\begin{proof}
Initially, the allocation is EFX by Lemma~\ref{lem:seed}, and hence
$\beta$-EFX. When we eliminate a cycle in
Line~\ref{line:ordered_rotate}, each agent on the cycle receives a
bundle that she values at more than $1/\beta$ times the value of her
previous bundle. Every other agent keeps her bundle.

The rotation only changes who holds each bundle.
Since no agent's value for her own bundle decreases, the allocation
remains $\beta$-EFX.

Now consider Line~\ref{line:ordered_add}, where we add a good $g$ to
the bundle $X_s$ of a source $s$. Immediately before adding the item, we have
\begin{equation}\label{eq:source}
    \beta v_i(X_s)\le v_i(X_i)\qquad\text{for every }i\in N.
\end{equation}
This follows because $s$ has no incoming edge. Since every good in $X_s$ precedes
$g$ in the common ranking, for every $h\in X_s\cup\{g\}$ and $i \in N$,
\[
    \beta v_i\bigl((X_s\cup\{g\})\setminus\{h\}\bigr)
    \le \beta v_i(X_s)\le v_i(X_i).
\]
Thus, every other agent satisfies $\beta$-EFX with respect to the
enlarged bundle. Agent $s$ weakly gains from the addition, so her
comparisons with all other bundles continue to hold.
\end{proof}

Algorithm~\ref{alg:mult_envy_cycles} runs in polynomial time by the
same argument as for the envy-cycle elimination algorithm of
\citet{LiptonMMS04}.\footnote{A rotation permutes the same bundles and
weakly increases each agent's value for her own bundle. Thus no agent
starts $\beta$-envying a bundle, and each agent on the cycle no longer \(\beta\)-envies the bundle she receives. The number of edges in $G_\beta(X)$
therefore decreases with each rotation, giving at most $n(n-1)$ rotations
per good.}

% Any common order consistent with the agents' weak rankings suffices for
% this algorithm.\footnote{For comparison, the $4/5$-PMMS proof for
% ordinary Envy Cycle Elimination in \citet{FeldmanFNP26} uses a strict
% comparison between two singleton bundles. It suffices there to rank the
% first $n$ goods strictly. The first $n-1$ goods are then positive for
% every agent, so while an agent is empty she envies every nonempty
% bundle. The first $n$ goods therefore go to distinct agents, and every
% later singleton consists of one of these goods. For tied inputs, add
% $\varepsilon\max\{n-j+1,0\}$ to the value of $g_j$ after padding.
% Compare the constant and infinitesimal coefficients lexicographically.
% The resulting execution agrees with the perturbed algorithm for all
% sufficiently small $\varepsilon>0$. Its guarantees pass to the limit
% because bundle values and two-way maximin shares are continuous.}

\subsection{The PMMS Guarantee}

By Lemma~\ref{lem:invariants}, the final allocation is $\beta$-EFX.
It remains to prove the PMMS guarantee of Theorem~\ref{thm:ordered_pmms}.
Fix distinct agents $i$ and $j$. To bound $\mu_i(2,X_i\cup X_j)$, we will
consider the last good added to $X_j$ and the bundle that agent $i$
held at that time. The
following lemma gives a bound using only the goods in those bundles.
When its conditions fail, we use the gain that the first agent made in
a cycle to obtain a different bound.

\begin{lemma}\label{lem:two}
Let $X$ be a $\beta$-EFX allocation for $\beta\in[2/3,1]$. Fix distinct
agents $i$ and $j$ with $X_j\ne\emptyset$, and let $g$ be a good of
minimum value in $X_j$. Then
\[
 v_i(X_i)\ge \frac{5\beta}{3(1+\beta)}\,\mu_i(2,X_i\cup X_j)
\]
if at least one of the following holds:
\begin{enumerate}[label=\textup{(\roman*)}]
\item\label{item:ordered-one} $X_i$ contains a good $h$ such that
      $v_i(h)\ge\beta v_i(X_j\setminus\{g\})$.
\item\label{item:ordered-two} $X_i$ contains two goods that agent $i$
      values each at least as much as $g$.
\end{enumerate}
\end{lemma}

\begin{proof}
Consider a partition of $X_i\cup X_j$ into two bundles that attains
agent $i$'s maximin share. Write $P$ for the bundle she values less
and $Q$ for the other, breaking ties arbitrarily. If
$v_i(P)\le v_i(X_i)$, agent $i$ already receives her full pairwise
maximin share. We may therefore assume that she values both $P$ and
$Q$ more than $X_i$. Each must then contain a good from $X_j$, since
a subset of $X_i$ is worth at most $v_i(X_i)$.

Suppose first that condition~\ref{item:ordered-one} holds. The bundle containing
$h$ also contains a good from $X_j$, which is worth at least $v_i(g)$.
The other bundle is therefore worth at most
\[
 v_i(X_i\setminus\{h\})+v_i(X_j\setminus\{g\})
 \le v_i(X_i\setminus\{h\})+\frac{v_i(h)}{\beta}
 \le \frac{v_i(X_i)}{\beta},
\]
where the first inequality follows from condition~\ref{item:ordered-one},
and the second follows from $\beta\le 1$.
This gives the factor $\beta$, which is at least $5\beta/(3(1+\beta))$
for $\beta\ge 2/3$.

Now suppose that condition~\ref{item:ordered-two} holds. We show that
$v_i(Q)\ge 3v_i(g)$. If $X_j$ contains at least three goods, then
together with the two goods in~\ref{item:ordered-two} there are at
least five goods worth at least $v_i(g)$ each. One of $P$ and $Q$
contains at least three of them. Since $v_i(Q) \ge v_i(P)$, it holds that $v_i(Q) \ge 3v_i(g)$. Otherwise, $X_j$ contains at most two goods. Since $P$ and $Q$ each
contain a good from $X_j$, there are exactly two, one in each bundle. The bundle containing $g$ must
also contain both goods guaranteed in~\ref{item:ordered-two}. If it omitted
either one, it would gain only $g$ and lose a good worth at least
$v_i(g)$. Its value would then be at most $v_i(X_i)$,
contrary to our assumption. Therefore, one bundle is worth at
least $3v_i(g)$, so $v_i(Q)\ge 3v_i(g)$.

Since $P$ and $Q$ partition $X_i\cup X_j$, we have
\[
 v_i(X_i)+v_i(X_j\setminus\{g\})
 =v_i(P)+v_i(Q)-v_i(g)
 \ge v_i(P)+\tfrac23 v_i(Q)
 \ge \tfrac53\,\mu_i(2,X_i\cup X_j),
\]
where the first inequality uses $v_i(Q)\ge 3v_i(g)$, and the second uses
$v_i(Q)\ge v_i(P)=\mu_i(2,X_i\cup X_j)$.
Finally, $\beta$-EFX gives $v_i(X_j\setminus\{g\})\le v_i(X_i)/\beta$.
Substituting this bound proves the claim.
\end{proof}

\begin{proof}[Proof of Theorem~\ref{thm:ordered_pmms}]
Let $X$ be the allocation just before the zero-valued padding goods are
removed. We show that for every $\beta\in[2/3,1]$ the algorithm guarantees
the PMMS factor
\[
 \alpha(\beta)=\min\!\left\{\frac{5\beta}{3(1+\beta)},\,
                              \frac{4}{4+\beta}\right\}.
\]
Fix distinct agents $i$ and $j$. Every bundle still contains an initial
singleton or pair, so $X_j$ is nonempty. Let $g$ be its lowest-ranked good.
If either condition of Lemma~\ref{lem:two} holds, the lemma gives the
first factor.

Suppose now that neither condition holds. We first show that $X_j$
differs from every bundle produced in the initialization phase.
If $X_j$ were an initial singleton, then $X_j=\{g\}$ and
$v_i(X_j\setminus\{g\})=0$, so any good in $X_i$
satisfies condition~\ref{item:ordered-one}.
Suppose instead that $X_j$ is an initial pair. Every other initial
bundle contains either a good ranked above both goods of $X_j$ or two
goods ranked above $g$. Indeed, the singletons precede all paired goods, and among the
four goods in any two symmetric pairs, the highest- and lowest-ranked goods
belong to the same pair. Since the algorithm only adds
goods or exchanges whole bundles, $X_i$ contains one of these initial
bundles. Its goods therefore satisfy~\ref{item:ordered-one}
or~\ref{item:ordered-two}. This rules out an initial pair as well.

Since $X_j$ differs from every bundle produced during initialization,
at least one good was added to $X_j$ during the multiplicative
envy-cycle elimination phase. The goods were added in the common order,
so the lowest-ranked good in $X_j$, namely $g$, was the last one added
to $X_j$. Let $\widetilde X_i$ be the bundle held by agent $i$ just
before $g$ was added. The agent who held $X_j\setminus\{g\}$ at that
moment was a source. Moreover, $g$ was still unallocated at initialization,
so Lemma~\ref{lem:seed} gives agent $i$ an initial bundle worth at least
$2v_i(g)$. By~\eqref{eq:source} and the fact that her value never decreases
(Lemma~\ref{lem:invariants}),
\begin{equation}\label{eq:pre}
 v_i(\widetilde X_i)\ge \beta v_i(X_j\setminus\{g\}) \text{ and }
 v_i(\widetilde X_i)\ge 2v_i(g).
\end{equation}
If agent $i$ participated in no cycle after $g$ was added, then
$\widetilde X_i\subseteq X_i$. If $\widetilde X_i$ was a singleton,
its good would satisfy~\ref{item:ordered-one} by~\eqref{eq:pre}.
Otherwise it contained at least two goods, each of which preceded $g$ in the common ranking,
giving~\ref{item:ordered-two}. Hence agent $i$ participated in a
cycle after $g$ was added.

At that cycle, agent $i$ received a bundle worth more than $1/\beta$
times her previous bundle. Since her value never decreases,
$v_i(X_i)\ge v_i(\widetilde X_i)/\beta$.
It follows from~\eqref{eq:pre} that
$v_i(X_j\setminus\{g\})\le v_i(X_i)$ and
$v_i(g)\le (\beta/2)v_i(X_i)$. Since the smaller bundle in any
partition of $X_i \cup X_j$ is worth at most half the total value,
\[
 \mu_i(2,X_i\cup X_j)
 \le \frac{v_i(X_i)+v_i(X_j\setminus\{g\})+v_i(g)}{2}
 \le \left(1+\frac{\beta}{4}\right)v_i(X_i).
\]
This gives the second bound and proves the claimed PMMS guarantee.

It remains to choose $\beta$. The first term in $\alpha(\beta)$ is
increasing and the second is decreasing. They are equal when
$5\beta(4+\beta)=12(1+\beta)$, whose positive solution is
$\beta'=(2\sqrt{19}-4)/5$. Hence, for every $\beta\in[\beta',1]$ the
guarantee is $4/(4+\beta)$, and at $\beta=\beta'$ it is
$(16-2\sqrt{19})/9=\alpha^*$. The allocation is also $\beta$-EFX by
Lemma~\ref{lem:invariants}.

It remains to remove the padding goods. Since every agent values them
at zero, deleting them preserves both sides of every $\beta$-EFX
inequality for a remaining good. For PMMS, any two-way partition of
$X_i\cup X_j$ can be restricted to the original goods, and any partition
of the original goods in $X_i\cup X_j$ can be extended by adding back
the padding goods in the union. In both directions, the values of the
two parts are preserved. Thus agent $i$ retains both her bundle value
and her pairwise maximin share. The resulting allocation satisfies both
guarantees and is computed in polynomial time.
\end{proof}

Corollary~\ref{cor:poly_epmms} now follows from the reduction to
identical rankings in Proposition~\ref{prop:reduction_identical_rankings}.
Indeed, under identical rankings the $\alpha^*$-PMMS allocation we
compute is 
also $\alpha^*$-EPMMS
The reduction therefore gives a polynomial-time $\alpha^*$-EPMMS
algorithm for general additive valuations.

\section{Impossibility Results for PMMS}
\label{sec:impossibilities}

In this section we present two instances that admit no PMMS allocation.
The first shows that identical rankings do not guarantee the existence
of PMMS allocations. The second gives an improved upper bound on the
PMMS approximation factor using only two types of agents.

\subsection{Identical Rankings}
\label{sec:identical_counterexample}

Under identical rankings, EFX allocations always exist~\cite{PlautR17},
and Theorem~\ref{thm:ordered_pmms} guarantees a PMMS factor of
$\alpha^*\approx 0.8091$. We now show that the optimal PMMS factor can
be strictly below $1$ even for three agents with a common strict ranking.

\begin{restatable}{theorem}{thmidenticalcounter}
\label{thm:thmidenticalcounter}
\label{thm:identical_counterexample}
There exists an instance with three agents and $15$ goods in which the
agents have positive integer additive valuations and the same strict
ranking of the goods, yet no PMMS allocation exists.
\end{restatable}

\begin{proof}
We prove the theorem by applying a reduction to the nine-good
counterexample of \citet[Theorem~1]{Golz26}. The resulting instance has
a common strict ranking, and any PMMS allocation of this instance would
induce a PMMS allocation of the original one. We give an overview of the
reduction here and defer the general construction and its proof to
Appendix~\ref{sec:app_identical_reduction}.

The table gives the agents' values in the original instance. All three
agents rank the six goods on the right as
$a_1\succ a_2\succ c\succ b_1\succ b_2\succ d$.
\begin{center}
\begin{tabular}{c*{3}{r}@{\hspace{1.7em}}*{6}{r}}
\toprule
 & \multicolumn{3}{c}{Goods to be replaced} & \multicolumn{6}{c}{Retained goods} \\
\cmidrule(lr){2-4}\cmidrule(lr){5-10}
 & $a_3$ & $b_3$ & $b_4$ & $a_1$ & $a_2$ & $c$ & $b_1$ & $b_2$ & $d$ \\
\midrule
$v_1$ & 137 & 21 & 29 & 143 & 133 & 38 & 22 & 20 & 2 \\
$v_2$ & 133 &  1 &  1 & 159 & 140 & 35 & 15 &  8 & 2 \\
$v_3$ & 134 & 20 & 28 & 135 & 133 & 40 & 13 & 11 & 2 \\
\bottomrule
\end{tabular}
\end{center}

We retain the six goods on the right and multiply each agent's value
for them by four. We replace $a_3,b_3,b_4$, in that order, by the
triples $\{x_s,y_s,z_s\}$ for $s=1,2,3$. Each triple has a
\emph{base value}, a common starting value for its three goods and for
all three agents. Each agent values $z_s$ at the base value, $y_s$ at
one more, and $x_s$ at the base value plus four times her value for the
replaced good.

We choose the bases $48{,}000$, $12{,}000$, and $3{,}000$, respectively.
These values ensure that every agent ranks each good in an earlier
triple above every good in a later triple. For example, the first
triple replaces $a_3$, which agent $1$ values at $137$, so she values
$x_1$ at $48{,}000+4\cdot137=48{,}548$.
The following tables give the new values, with the goods listed in their
common strict order.
\begin{center}
\begin{tabular}{c*{9}{r}}
\toprule
 & $x_1$ & $y_1$ & $z_1$ & $x_2$ & $y_2$ & $z_2$ & $x_3$ & $y_3$ & $z_3$ \\
\midrule
$v'_1$ & 48548 & 48001 & 48000 & 12084 & 12001 & 12000 & 3116 & 3001 & 3000 \\
$v'_2$ & 48532 & 48001 & 48000 & 12004 & 12001 & 12000 & 3004 & 3001 & 3000 \\
$v'_3$ & 48536 & 48001 & 48000 & 12080 & 12001 & 12000 & 3112 & 3001 & 3000 \\
\bottomrule
\end{tabular}

\smallskip
\begin{tabular}{c*{6}{r}}
\toprule
 & $a_1$ & $a_2$ & $c$ & $b_1$ & $b_2$ & $d$ \\
\midrule
$v'_1$ & 572 & 532 & 152 & 88 & 80 & 8 \\
$v'_2$ & 636 & 560 & 140 & 60 & 32 & 8 \\
$v'_3$ & 540 & 532 & 160 & 52 & 44 & 8 \\
\bottomrule
\end{tabular}
\end{center}
Suppose the new instance admits a PMMS allocation. The bases force it
to give each agent one good from each triple. Indeed, at the
first unevenly split triple, an agent who receives none could take one
good from an agent who receives at least two and, by the choice of the
bases, strictly prefer both resulting bundles to her original bundle.

Now give each replaced good to the owner of the corresponding $x_s$
and keep the other six goods with their owners. As shown in
Appendix~\ref{sec:app_identical_reduction}, this would give a PMMS
allocation of the original instance, a contradiction.
\end{proof}

\subsection{Two Types of Agents}
\label{sec:two_types_upper}

In~\cite{FeldmanFNP26}, it was shown that an EPMMS allocation always
exists when the agents have at most two distinct valuation functions.
For PMMS, \citet{Aziz26PMMS} gave a counterexample with four agents,
two of each type, and $52$ goods. We construct a two-type instance
whose optimal PMMS factor is approximately $0.97205$. This improves
the upper bounds of $226/227$ due to \citet{BeiLLLT26} and $78/79$
due to \citet{Golz26} for general additive valuations.

\begin{restatable}{theorem}{thmtwotypesupper}
\label{thm:thmtwotypesupper}
\label{thm:two_types_upper}
There exists an instance with six agents of two types and $25$ goods
whose optimal PMMS factor is $t=(\sqrt{79}-5)/4\approx 0.97205$.
\end{restatable}

\begin{proof}
There are five copies each of goods $A$ and $B$, and fifteen copies of
good $C$. The two types of agents agree on the value of $C$ and
exchange the values of $A$ and $B$.
\begin{center}
\begin{tabular}{lccc}
\toprule
Value per copy & $A$ & $B$ & $C$ \\
\midrule
$v_1=v_2=v_3$ & $4t-3$ & $16(1-t)$ & $1$ \\
$v_4=v_5=v_6$ & $16(1-t)$ & $4t-3$ & $1$ \\
\bottomrule
\end{tabular}
\end{center}
We first exhibit an allocation with factor $t$. The table represents
each bundle by its numbers of goods of types $A,B,C$, in that order.
\begin{center}
\begin{tabular}{lcc}
\toprule
Agent $i$ & $X_i$ & $v_4(X_i)$ \\
\midrule
$1,2,3$ & $(1,0,3)$ & $19-16t$ \\
$4,5$   & $(0,2,2)$ & $8t-4$ \\
$6$     & $(2,1,2)$ & $31-28t$ \\
\bottomrule
\end{tabular}
\end{center}
Each of agents $1,2,3$ receives value $4t$. The union of any two
bundles contains at most nine goods, each worth at most one. In any partition of this union into two bundles,
at least one bundle contains at most four goods and is therefore worth
at most four. It follows that these agents satisfy $t$-PMMS.
Agent $1$ attains this ratio against agent $6$. She can put four copies
of $C$ on one side and all remaining goods on the other. The two
parts are worth $4$ and $8-4t>4$, respectively, giving
$v_1(X_1)=4t=t\,\mu_1(2,X_1\cup X_6)$.

For agents $4,5,6$, the table gives $v_4(X_i)\ge 8t-4$ for
$i\in\{4,5,6\}$ and $v_4(X_j)\le 31-28t$ for every $j\in[6]$.
Since a pairwise maximin share is at most half the total value of the
two bundles, it is at most $31-28t$ for these agents. Moreover,
\[
 (8t-4)-t(31-28t)=\frac{181-186t}{2}>0,
\]
where we used $8t^2+20t=27$ and $0.9720<t<0.9721$. Thus all six agents
satisfy $t$-PMMS.

It remains to rule out an allocation with factor strictly greater
than $t$. Appendix~\ref{sec:app_two_types_verification} verifies this
by enumerating allocations up to permutations of identical goods and
agents of the same type.
\end{proof}

\section{Conclusions and Open Problems}

We improve the approximation guarantees for PMMS and EPMMS in two ways.
Under identical rankings, relaxing EFX allows our variant of envy-cycle
elimination to improve the PMMS factor beyond $4/5$. For general additive
valuations, an approximate no-regret lemma allows us to apply the
lone-divider method directly to EPMMS, yielding a factor of $2(\sqrt{2}-1)$.

Our main open question is whether every additive instance admits an exact
EPMMS allocation. By Proposition~\ref{prop:reduction_identical_rankings},
it suffices to answer this question under identical rankings. The case of
four agents is already open. For three agents, the distinction between
PMMS and EPMMS arises even under a common strict ranking. The instance
in Theorem~\ref{thm:identical_counterexample} admits no PMMS allocation,
yet it admits an EPMMS allocation by~\cite{FeldmanFNP26}.

For PMMS under identical rankings, our results raise a question about
the role of EFX. Is there a constant $\alpha>4/5$ such that every such
instance admits an allocation that is both EFX and $\alpha$-PMMS?
More generally, what is the best PMMS factor that can be guaranteed
under identical rankings?

For general additive valuations, the gap between Kurokawa's guarantee
of $(\sqrt{17}-1)/4$~\cite{Kurokawa17} and our upper bound of
$(\sqrt{79}-5)/4$ remains open. Our upper bound already holds for two
valuation types. Can one obtain a stronger PMMS guarantee in this
setting than is currently known for general additive valuations?
\section*{Acknowledgments}
We thank Amos Fiat for many helpful discussions.

\paragraph{AI disclosure.}
The results in this paper were obtained with the assistance of ChatGPT Astra.
The authors have rewritten the statements and proofs, provided their own
explanations, and take full responsibility for the paper.

\bibliographystyle{plainnat}
\bibliography{ref}

\appendix
\section{Failure of Exact No-Regret for EPMMS}
\label{app:exact_lone_divider}

Consider the example of \citet[Lemma~A.6]{FeldmanFNP26} with three agents
and six goods. One agent values the goods at $1,4,4,6,6,6$. We represent
each bundle by the values of its goods.

The agent rejects $A=\{1,4,4\}$. Indeed, every partition of the three
remaining goods into two bundles puts at least two goods worth $6$
together. Repartition these two goods with $A$ gives a partition into
bundles worth $6+4=10$ and $6+4+1=11$, both more than $v(A)=9$.

After $A$ is removed, the singleton $B=\{6\}$ is EPMMS-feasible for
two agents, since $\mu(2,\{6,6,6\})=6$. In the original instance,
however, every partition of the other five goods into two bundles puts
at least three goods together. Moving the least-valued of these goods
to $B$ gives two bundles each worth more than $6$. Thus $B$ becomes
EPMMS-feasible only after the rejected bundle $A$ is removed.
\section{A Reduction to a Common Strict Ranking}
\label{sec:app_identical_reduction}

We give the reduction used in Theorem~\ref{thm:identical_counterexample}.
We replace each of $k$ goods by a triple. We first show that every PMMS
allocation gives each agent one good from each triple. We then show
how to recover a PMMS allocation of the original instance by assigning
each replaced good to the owner of the good carrying its scaled value.

\begin{theorem}\label{thm:identical_reduction}
Consider a three-agent instance with $m$ goods and positive integer
additive valuations. Suppose that removing $k\ge 1$ goods leaves a set
of goods on which the agents have the same strict ranking. Then there
is a three-agent instance with $m+2k$ goods, positive integer additive
valuations, and a common strict ranking, such that every PMMS allocation
of the new instance induces a PMMS allocation of the original instance.
\end{theorem}

Taking $k=m$ covers every three-agent instance with positive integer
additive valuations.

\begin{proof}
\emph{Constructing the instance.}
Let $h_1,\ldots,h_k$ be the goods to be replaced. For every retained
good $g$, set $v'_i(g)=(k+1)v_i(g)$ for each agent $i$. Replace each
$h_s$ by three goods $x_s,y_s,z_s$, giving $m+2k$ goods in total.

For each triple $s$, we choose a common starting value for all three
goods and all three agents, called its \emph{base value} $B_s$.
For each agent $i$, set
\begin{equation}\label{eq:construction}
 v'_i(x_s)=B_s+(k+1)v_i(h_s),\qquad
 v'_i(y_s)=B_s+1,\qquad v'_i(z_s)=B_s.
\end{equation}

We choose the bases to force each triple to be split evenly in any PMMS
allocation. Fix an agent $i$. After subtracting $B_s$ from her value
for each good in triple $s$, $x_s$ contributes
$(k+1)v_i(h_s)$, $y_s$ contributes one, and $z_s$ contributes zero.
The $x_s$ goods and the retained goods account for every original good
exactly once. Their contributions sum to $(k+1)v_i(M)$, and the $k$
goods of the form $y_s$ contribute another $k$.

Starting with the last triple and proceeding to the first, choose an
integer $B_s$ such that
\begin{equation}\label{eq:separation}
 B_s > 3\sum_{r>s} B_r + (k+1)\max_{i\in[3]}v_i(M)+k.
\end{equation}
Here $3\sum_{r>s}B_r$ accounts for the three goods in each later
triple, and the remaining terms bound the total after subtracting all
base values.

It follows from~\eqref{eq:separation} that every agent ranks each good in triple $s$ above every
good in a later triple and above every retained good. Within a triple,
every agent ranks $x_s$ above $y_s$ above $z_s$, since
$(k+1)v_i(h_s)\ge 2$. The retained goods keep their common strict
ranking. For the instance in Section~\ref{sec:identical_counterexample},
$k=3$ and $\max_i v_i(M)=545$. Its bases $(48{,}000,12{,}000,3{,}000)$
satisfy~\eqref{eq:separation} since $B_s-3\sum_{r>s}B_r=3{,}000>
4\cdot545+3$ for each $s\in[3]$.

\smallskip
\noindent\emph{Each agent receives one good from each triple.}
Let $X'$ be a PMMS allocation of the new instance. Suppose some triple
is split unevenly, and let $s$ be the first such triple. Some agent $i$ receives
none of its goods, and some agent $j$ receives at least two. Agent $i$
has one good from each earlier triple, so
\[
 v'_i(X'_i)
 \le \sum_{r<s}B_r+3\sum_{r>s}B_r+(k+1)v_i(M)+k
 < \sum_{r\le s} B_r,
\]
where the strict inequality follows from~\eqref{eq:separation}.
Move one good of triple $s$ from $X'_j$ to $X'_i$. Agent $i$ strictly
prefers the enlarged bundle to $X'_i$. She also values the other bundle
at least $\sum_{r\le s}B_r$, since it still contains a good from each
of the first $s$ triples. This gives a partition of $X'_i\cup X'_j$ into two
bundles, each worth more to $i$ than $X'_i$, contradicting PMMS.

\smallskip
\noindent\emph{Recovering a PMMS allocation of the original goods.}
Form an allocation $X$ of the original instance by assigning
each $h_s$ to the owner of $x_s$ and keeping each retained good with
its owner. Suppose $X$ violates PMMS. Then there are agents $i\ne j$
and a partition $(Y_1,Y_2)\in\Pi_2(X_i\cup X_j)$ such that
\[
 \min_{\ell\in[2]}v_i(Y_\ell)\ge v_i(X_i)+1,
\]
where the gap of at least one follows from integrality.
We construct a partition $(Y'_1,Y'_2)$ of $X'_i\cup X'_j$.
Place each retained good on the same side as in $(Y_1,Y_2)$.
The union contains two goods from each triple. If one of the two
is $x_s$, place it on the side containing $h_s$ and place the other
good on the opposite side. Otherwise, give one good to each side in
either order.

Each of $Y'_1,Y'_2$ and $X'_i$ contains one good from every triple,
so the base values cancel in each comparison. The goods of the form
$y_s$ contribute at most $k$ extra units to $X'_i$, whereas the
improvement of at least one in the original instance is multiplied
by $k+1$. Hence
\[
 \min_{\ell\in[2]} v'_i(Y'_\ell)-v'_i(X'_i)
 \ge (k+1)\bigl(\min_{\ell\in[2]} v_i(Y_\ell)-v_i(X_i)\bigr)-k
 \ge (k+1)-k=1.
\]
This contradicts PMMS for $X'$. Hence $X$ is PMMS.
\end{proof}

\section{Verification of the Two-Type Upper Bound}
\label{sec:app_two_types_verification}

We show that every allocation of the instance in
Theorem~\ref{thm:two_types_upper} has PMMS factor at most
$t=(\sqrt{79}-5)/4$. As in Section~\ref{sec:two_types_upper}, we identify
each bundle with its count vector. Let $c=(5,5,15)$ be the counts of all
goods. For each of the two valuations and each integer vector $0\le s\le c$,
we compute
\begin{equation}\label{eq:two_type_benchmark}
 \mu_i(2,s)=\max_{0\le u\le s}\min\{v_i(u),v_i(s-u)\},
\end{equation}
where $u$ ranges over integer vectors and inequalities hold
coordinatewise. Indeed, choosing $u$ specifies how many copies of each
good to put in one bundle. The remaining copies form the other bundle.

For an allocation to have factor strictly greater than $t$, every
ordered pair of distinct agents $i,j$ must satisfy
\begin{equation}\label{eq:two_type_strict}
 \mu_i(2,X_i+X_j)>0
 \quad\Longrightarrow\quad
 v_i(X_i)>t\,\mu_i(2,X_i+X_j).
\end{equation}
Once $X_i$ and $X_j$ are assigned, completing the allocation cannot
change this comparison.

Starting with the empty assignment, we assign bundles to agents in
the order $1,\ldots,6$. For each of the first five agents, we try every
bundle contained in the remaining goods. Agent $6$ receives all
remaining goods. Each time a bundle is assigned, we retain the
assignment only if~\eqref{eq:two_type_strict} holds in both directions
between its recipient and each earlier agent. Within each valuation
type, we consider bundles in nondecreasing lexicographic order. This
suffices because relabeling agents of the same type preserves all PMMS
comparisons. The numbers of surviving assignments are
\begin{center}
\begin{tabular}{lrrrrrrr}
\toprule
Number of assigned agents & $0$ & $1$ & $2$ & $3$ & $4$ & $5$ & $6$ \\
\midrule
Surviving assignments & $1$ & $576$ & $1601$ & $1727$ & $4246$ & $3008$ & $0$ \\
\bottomrule
\end{tabular}
\end{center}
Every allocation with factor strictly greater than $t$ would survive
all six steps after relabeling. Since no complete assignment survives,
the optimal factor is at most $t$.

All comparisons can be made with integers. The values of bundles and
their pairwise maximin shares are linear in $t$. To evaluate a comparison
in~\eqref{eq:two_type_strict}, we reduce the quadratic term using
$8t^2=27-20t$. After clearing denominators and substituting the value of
$t$, it suffices to determine the sign of $a+b\sqrt{79}$ for integers
$a,b$. When the two terms have opposite signs, comparing $a^2$ with
$79b^2$ determines which term has larger absolute value.

\subsection{Verification code}
The following Python program checks that the allocation in
Theorem~\ref{thm:two_types_upper} attains $t$ and that no allocation
has a larger PMMS factor.

Run \texttt{python3 verify\_two\_types.py} to reproduce the counts above.
The program uses only the Python standard library.

\begin{lstlisting}[
    language=Python,
    basicstyle=\footnotesize\ttfamily,
    columns=fullflexible,
    keepspaces=true,
    showstringspaces=false,
    breaklines=true
]
"""Verify the six-agent PMMS example. Run with Python 3 and no dependencies.

A bundle is its count vector for goods A, B, C. A value (p, q) denotes
p + q*t, where t = (sqrt(79) - 5)/4. All arithmetic is exact.
"""

from functools import cmp_to_key
from itertools import product


COPIES = (5, 5, 15)
AGENT_TYPES = (0, 0, 0, 1, 1, 1)
VALUATIONS = (
    ((-3, 4), (16, -16), (1, 0)),
    ((16, -16), (-3, 4), (1, 0)),
)
WITNESS = ((1, 0, 3),) * 3 + ((0, 2, 2),) * 2 + ((2, 1, 2),)
ZERO = (0, 0)


def sign(n):
    return (n > 0) - (n < 0)


def compare(left, right):
    """Sign of left minus right, with each argument in the (1, t) basis."""
    p, q = left[0] - right[0], left[1] - right[1]
    # 4*(p + q*t) = (4*p - 5*q) + q*sqrt(79).
    r = 4 * p - 5 * q
    if r * q >= 0:
        return sign(r + q)
    return sign(r) * sign(r * r - 79 * q * q)


def compare_to_threshold(own, share):
    """Sign of own - t*share. A zero share imposes no restriction."""
    if share == ZERO:
        return 1
    p, q = share
    # 8*t*(p + q*t) = 27*q + (8*p - 20*q)*t.
    return compare((8 * own[0], 8 * own[1]), (27 * q, 8 * p - 20 * q))


def subtract(total, part):
    return tuple(x - y for x, y in zip(total, part))


def bundle_counts(limit):
    return product(*(range(c + 1) for c in limit))


def value_table(row, bundles):
    return {x: tuple(sum(n * a for n, a in zip(x, coeffs))
                     for coeffs in zip(*row)) for x in bundles}


def compute_shares(values, subbundles):
    ordered = sorted(set(values.values()), key=cmp_to_key(compare))
    rank = {value: i for i, value in enumerate(ordered)}
    shares = {}
    for total, parts in subbundles.items():
        smaller_values = (min(values[x], values[subtract(total, x)], key=rank.get)
                          for x in parts)
        shares[total] = max(smaller_values, key=rank.get)
    return shares


def check_witness(values, shares):
    if tuple(map(sum, zip(*WITNESS))) != COPIES:
        raise AssertionError("The witness does not allocate all goods.")
    binding = []
    for i, x in enumerate(WITNESS):
        typ = AGENT_TYPES[i]
        own = values[typ][x]
        for j, y in enumerate(WITNESS):
            if i == j:
                continue
            total = tuple(a + b for a, b in zip(x, y))
            relation = compare_to_threshold(own, shares[typ][total])
            if relation < 0:
                raise AssertionError(f"The witness fails for agents {i + 1}, {j + 1}.")
            if relation == 0:
                binding.append((i + 1, j + 1))
    if binding != [(1, 6), (2, 6), (3, 6)]:
        raise AssertionError(f"Unexpected binding comparisons: {binding}")
    print("The witness attains t. Binding comparisons (i, j):", binding)


def count_strict_assignments(values, shares, subbundles):
    # Tabulate both directed comparisons for every feasible pair of bundles.
    compatible = {(a, b): set() for a, b in product(range(2), repeat=2)}
    for total, parts in subbundles.items():
        for x in parts:
            y = subtract(total, x)
            for a, b in compatible:
                if (compare_to_threshold(values[a][x], shares[a][total]) > 0
                        and compare_to_threshold(values[b][y], shares[b][total]) > 0):
                    compatible[a, b].add((x, y))

    counts = [0] * (len(AGENT_TYPES) + 1)

    def extend(chosen, remaining):
        i = len(chosen)
        counts[i] += 1
        if i == len(AGENT_TYPES):
            return
        typ = AGENT_TYPES[i]
        candidates = (remaining,) if i == len(AGENT_TYPES) - 1 else subbundles[remaining]
        for x in candidates:
            if i and typ == AGENT_TYPES[i - 1] and x < chosen[-1]:
                continue  # Sort bundles among agents with the same valuation.
            if all((y, x) in compatible[AGENT_TYPES[j], typ] for j, y in enumerate(chosen)):
                extend(chosen + (x,), subtract(remaining, x))

    extend((), COPIES)
    return counts


def main():
    subbundles = {total: list(bundle_counts(total)) for total in bundle_counts(COPIES)}
    values = [value_table(row, subbundles) for row in VALUATIONS]
    shares = [compute_shares(v, subbundles) for v in values]
    check_witness(values, shares)
    counts = count_strict_assignments(values, shares, subbundles)
    print("Surviving assignments at depths 0 through 6:", counts)
    if counts != [1, 576, 1601, 1727, 4246, 3008, 0]:
        raise AssertionError("The search differs from the counts in the proof.")
    print("No complete allocation has PMMS factor above t.")


if __name__ == "__main__":
    main()
\end{lstlisting}

\end{document}